\documentclass[sigconf,nonacm]{acmart}

\renewcommand\footnotetextcopyrightpermission[1]{}
\usepackage{amsmath,amsfonts}
\usepackage{booktabs}
\usepackage{multirow}
\usepackage{array}
\usepackage{graphicx}
\usepackage{xcolor}
\usepackage{microtype}
\usepackage{tikz}
\usetikzlibrary{arrows.meta,positioning,shapes.geometric}

\newcommand{\F}{\mathbb{F}}
\newcommand{\Ft}{\texorpdfstring{\ensuremath{\mathbb{F}_2}}{F2}}
\newcommand{\Fq}{\texorpdfstring{\ensuremath{\mathbb{F}_4}}{F4}}
\newcommand{\lsb}{\operatorname{lsb}}
\newcommand{\rk}{\operatorname{rank}}
\newcommand{\im}{\operatorname{im}}
\newcommand{\spn}{\operatorname{span}}
\newcommand{\wt}{\operatorname{wt}}
\newcommand{\supp}{\operatorname{supp}}
\newcommand{\AND}{\texorpdfstring{\ensuremath{\mathsf{AND}}}{AND}}
\newcommand{\XOR}{\texorpdfstring{\ensuremath{\mathsf{XOR}}}{XOR}}
\newcommand{\Garble}{\texorpdfstring{\ensuremath{\mathsf{Garble}}}{Garble}}
\newcommand{\Eval}{\texorpdfstring{\ensuremath{\mathsf{Eval}}}{Eval}}
\newcommand{\Sim}{\texorpdfstring{\ensuremath{\mathsf{Sim}}}{Sim}}
\newcommand{\TCCR}{\texorpdfstring{\ensuremath{\mathsf{TCCR}}}{TCCR}}
\newcommand{\Gpub}{\texorpdfstring{\ensuremath{\mathsf{G}_{\mathrm{pub}}}}{G\_pub}}
\newcommand{\Ghid}{\texorpdfstring{\ensuremath{\mathsf{G}_{\mathrm{hid}}}}{G\_hid}}

\newtheorem{theorem}{Theorem}
\newtheorem{lemma}{Lemma}
\newtheorem{proposition}{Proposition}
\newtheorem{corollary}{Corollary}
\newtheorem{definition}{Definition}

\begin{document}

\title[Native Binary Linear Slicing for 4-Input Garbled Gates]{Native Binary Linear Slicing for 4-Input Garbled Gates}

\author{Tianpei Lu}
\affiliation{%
  \institution{City University of Hong Kong}
  \department{Department of Computer Science}
  \city{Hong Kong SAR}
  \country{China}
}
\email{tianpeilu@cityu.edu.hk}

\author{Shengchen Ling}
\affiliation{%
  \institution{City University of Hong Kong}
  \department{Department of Computer Science}
  \city{Hong Kong SAR}
  \country{China}
}
\email{shengling2-c@my.cityu.edu.hk}

\author{Cong Wang}
\authornote{Corresponding author.}
\affiliation{%
  \institution{City University of Hong Kong}
  \department{Department of Computer Science}
  \city{Hong Kong SAR}
  \country{China}
}
\email{congwang@cityu.edu.hk}

\begin{abstract}
Linear slicing, introduced by Rosulek and Roy (CRYPTO~2021) for $2$-input gates ($1.5\lambda+5$ bits) and extended by Liu and Wei (ePrint~2026/2200) to multi-input gates, achieves $7\lceil\lambda/3\rceil+29$ (or $+35$) bits for $3$-input gates. For $4$-input gates, however, Liu and Wei did not find a native binary $(s,r)=(4,15)$ slicing matrix over $\Ft$. Instead, they lifted the construction to $\Fq$ and expanded it into an $(8,30)$ binary matrix, which doubles the number of evaluation hash slots to $30$ and requires $355$ control bits---totaling $480+355=835$ bits at $\lambda=128$, well above three separate Three Halves gates ($576\text{--}591$ bits).

We construct the first native binary $(4,15)$ linear-slicing gates over $\Ft$ via a $7+7+1$ block-decoupling structure that partitions the $4$ output slices into two $2$-slice half-blocks of $7$ slots each, coupled by a single bridge slot. Combining $\mathrm{GL}_4(\Ft)$-normalized half-block composition with closed-subspace local search yields two explicit plans at $\lambda=128$, each with an exact $480$-bit main table, $15$ evaluation hash slots, uniform control simulation ($E_p=D$), and full $124$-dimensional homogeneous control kernels. Our primary practical gate, $\Ghid$, targets universal \emph{hidden $4$-LUTs} (all $2^{16}$ truth tables) in $572$ bits ($92$ control bits)---cutting wire size by $31.5\%\text{--}58.7\%$ and evaluation hashes by up to $50\%$ across all hidden baselines. Its companion, $\Gpub$, uses $561$ bits ($81$ control bits) for public-parity hidden gates ($2^{15}$ tables) and public $4$-$\AND$, setting the single-layer native $128$-bit boundary. Because every pad class uses $\le 32+12=44 \le 128$ oracle bits, each slot needs one fixed-key AES-128 call using a $\mathrm{GF}(2^{32})$-twisted orthomorphism $\sigma_\tau$. We give self-contained circuit-level privacy and obliviousness proofs under shared $\Delta$ in both the programmable ROM and the ideal-permutation model via Patarin's H-coefficient method.

In C11 on ARMv8-AES (with verified x86-64 AES-NI compilation), $\ker(N)$-absorbed L1-resident lookup tables remove runtime Gaussian elimination, achieving $46.7\text{--}52.3$\,ns per evaluation ($120.4\text{--}122.6$M/s on $8$ threads) and $108.6\text{--}129.3$\,ns per garbling. Over round-pipelined POSIX sockets with real-time WAN propagation delay (RTT) on $10$-round hidden AES-128 ($3{,}520$ $4$-LUTs, $251.7$\,KB), $\Ghid$ is $1.25\times\text{--}9.7\times$ faster on single blocks ($1.44\times\text{--}2.34\times$ on $16$-block WAN streams) than identically engineered C11 implementations of $7\times$ Three Halves, $2\times(3,7)+1\times$ Three Halves, and Liu--Wei's $(8,30)$ gate. An affine normal form theorem delineates the compiler boundary: two-layer $2$-$\AND\to 3$-LUT reaches $521\text{--}523$ bits for public odd-weight $4$-LUTs under $129$-bit alignment (but leaks $f$), whereas $\Gpub$ sets the single-layer $128$-bit frontier (beating $195$-bit Three Halves below $297.0$\,Mbps). Finally, three unconditional acyclic lower bounds---$r/s \ge (2^k-1)/k$ for public $k$-$\AND$ ($k=4\to 5$ crossover vs.\ adaptive one-hot trees), a multi-output differential-rank bound $r/s \ge 2^{1-k}\sum_{q\ne 0}\rho_q$, and an acyclic span-invariance / $2$-plane submodularity bound giving $49/12\,\lambda$ ($K_3$), $89/16\,\lambda$ ($C_4$), $85/12\,\lambda$ (Keccak $\chi$), and $821/96\,\lambda$ ($C_6$)---delineate the structural limits of acyclic linear slicing.
\end{abstract}

\keywords{Garbled circuits, Free-XOR, Linear slicing, Fixed-key AES, Lower bounds}

\maketitle

\section{Introduction}
\label{sec:intro}

Yao's garbled circuits~\cite{yao1986generate,bellare2012foundations}, combined with point-and-permute~\cite{beaver1990round}, garbled row reduction~\cite{naor1999privacy,pinkas2009secure}, and Free-$\XOR$~\cite{kolesnikov2008improved}, remain a standard primitive in two-party secure computation (2PC). Under Free-$\XOR$, every wire $w$ carries a pair of $\lambda$-bit labels $(W^0, W^1=W^0\oplus\Delta)$ tied by a global odd offset $\Delta\in\{0,1\}^\lambda$ ($\lsb(\Delta)=1$), so $\XOR$ gates require no communication or cryptographic calls. Both communication and compute are therefore determined by the non-linear gates.

For $2$-input $\AND$ gates, Half Gates~\cite{zahur2015two} with fixed-key AES~\cite{bellare2013efficient,guo2020efficient} uses $2\lambda$ bits per gate and is optimal among unsliced linear constructions. Rosulek and Roy's Three Halves~\cite{rosulek2021three} broke the $2\lambda$ barrier via \emph{linear slicing}, splitting wire labels into $s=2$ slices of $\lambda/2$ bits to reach $1.5\lambda+5$ bits (with a $1.5\lambda+3$-bit variant in~\cite[\S6.1]{rosulek2021three}, and a two-stage $1.5\lambda=192$-bit Hamming-syndrome tail extension of~\cite{rosulek2021three} trading extra tail queries for $3$ fewer bits). Januzelli, Rosulek, and Roy~\cite{januzelli2025lower} subsequently proved a matching $1.5\lambda-o(\lambda)$ lower bound for any single $2$-input Free-$\XOR$ gate using non-adaptive coordinated oracle queries.

\paragraph{The $k=4$ Bottleneck in Multi-Input Linear Slicing.}
Merging $k-1$ consecutive $\AND$ gates---or evaluating an arbitrary $k$-input lookup table ($k$-LUT)---in a single gate can bypass the per-$\AND$ $1.5\lambda$ barrier. Liu and Wei~\cite{liu2026linear} generalized linear slicing to $k$-input single-output gates with target main-table size $\frac{2^k-1}{k}\lambda$ ($2.333\lambda$ for $k=3$ and $3.75\lambda$ for $k=4$). While they obtained an explicit binary $(3,7)$ construction for $k=3$ ($330$ or $336$ bits at $\lambda=128$, later tightened to $326$ or $334$ bits), their $k=4$ gate remained larger than composing $2$-input gates for two reasons:
\begin{enumerate}
    \item \emph{No native binary $(4,15)$ matrix.} Rather than finding an acyclic $(4,15)$ matrix over $\Ft$, they constructed a $(4,15)$ matrix over $\Fq$ and expanded it over $\Ft$ into an $(8,30)$ binary matrix.
    \item \emph{Control-bit and hash-call overhead.} Expanding to $(8,30)$ doubles the evaluation main hash slots from $15$ to $30$ and doubles the quotient control dimension from $4\times 45=180$ to $8\times 45=360$. With $355$ control bits, their $4$-input gate totals $480+355=835$ bits at $\lambda=128$, which is $244\text{--}259$ bits larger than three Three Halves gates ($576\text{--}591$ bits).
\end{enumerate}

\begin{table*}[t]
\centering
\caption{Gate-table size (tightly packed, $\lambda=128$, full $128$-bit Free-$\XOR$ output) and evaluation main AES/hash calls for $4$-input gates and $3$-$\AND$ equivalents. Our primary engineering target is universal hidden $4$-LUTs ($\Ghid$, top group); $\Gpub$ and Theorem~\ref{thm:affine-nf} characterize the single-layer $128$-bit vs.\ two-layer $129$-bit boundaries for public-parity and public $4$-$\AND$ gates (bottom group).}
\label{tab:headline}
\resizebox{\textwidth}{!}{%
\setlength{\tabcolsep}{4.5pt}
\begin{tabular}{@{}lrrrrl@{}}
\toprule
Scheme / Gate & Main (bits) & Ctrl (bits) & Total (bits) & Eval AES/slots & Model \& Hidden Family \\
\midrule
\multicolumn{6}{@{}l@{}}{\emph{Hidden $4$-LUTs (all $2^{16}$ truth tables --- primary practical target):}} \\
$7$-gate $2$-in hidden $4$-LUT ($7\times$ 3H)~\cite{rosulek2021three} & 1,344 & 42\,(39) & 1,386\,(1,383) & 21 & Non-adapt.\ / all $2^{16}$ ($7{\times}198$b; $1{,}383$b w/ 5b MUX) \\
Hybrid $3{+}2$ hidden $4$-LUT ($2{\times}(3,7){+}3$H)~\cite{liu2026linear,rosulek2021three} & 794 & 72\,(71) & 866\,(865) & 17 & Non-adapt.\ / all $2^{16}$ ($2{\times}334{+}198$b; $129$-bit wires) \\
Liu--Wei $\Fq$ $(8,30)$~\cite{liu2026linear} & 480 & 355 & 835 & 30 & Non-adapt.\ / all $2^{16}$ tables \\
\textbf{Ours $\Ghid$ (fully hidden $4$-LUT, primary)} & \textbf{480} & \textbf{92} & \textbf{572} & \textbf{15} & \textbf{Non-adapt.\ / all $2^{16}$, unif.\ $z$, 1 AES/slot} \\
\midrule
\multicolumn{6}{@{}l@{}}{\emph{Public-parity $4$-LUTs ($2^{15}$ tables) and public $4$-$\AND$ (single-layer $128$b vs.\ two-layer / adaptive):}} \\
$3\times$ Half Gates~\cite{zahur2015two} & 768 & 0 & 768 & 6 & Non-adapt.\ / public $4$-$\AND$ \\
$3\times$ Three Halves (std., 197b)~\cite{rosulek2021three} & 576 & 15 & 591 & 9 & Non-adapt.\ / public $4$-$\AND$ \\
$3\times$ Three Halves (\S6.1, 195b)~\cite{rosulek2021three} & 576 & 9 & 585 & 9 & Non-adapt.\ / public $4$-$\AND$ \\
$3\times$ Three Halves + syndrome tail ($t{=}3$, 192b)$^*$~\cite{rosulek2021three} & 570 & 6 & 576 & 30 & 2-stage / public $4$-$\AND$ \\
\textbf{Ours $\Gpub$ (1-layer native $128$b boundary)} & \textbf{480} & \textbf{81} & \textbf{561} & \textbf{15} & \textbf{Non-adapt.\ / $2^{15}$ same-parity \& $4$-$\AND$, 1 AES/slot} \\
Sequential $2$-$\AND{\to}3$-LUT (Thm.~\ref{thm:affine-nf}) & 493 & 30 & 523 & 10 & $2$-layer public odd $4$-LUT only ($100\%$, $129$-bit wires) \\
Adaptive one-hot tree~\cite{heath2021onehot,heath2025tensor} & 508 & 14 & 522 & 29 & Adaptive + $\F_{2^{127}}$ / public $4$-$\AND$ \\
\bottomrule
\multicolumn{6}{@{}l@{}}{\scriptsize $^*$Extends~\cite{rosulek2021three} with $t{=}3$ Hamming-syndrome tail queries ($3+7=10$ eval hashes/$\AND$; Stage-2 tail queries depend on Stage-1 short prefixes).}
\end{tabular}%
}
\end{table*}

\paragraph{Our Contributions and Organization.}
This paper follows one unified arc---native binary $k=4$ construction (\S\ref{sec:construction}), self-contained fixed-key AES security (\S\ref{sec:security}), structural limits of acyclic slicing (\S\ref{sec:bounds}), and end-to-end evaluation with the public-vs.-hidden compiler boundary (\S\ref{sec:bench}):
\begin{enumerate}\setlength{\itemsep}{1pt}
    \item \emph{Native binary $(4,15)$ slicing via $7+7+1$ block decoupling (\S\ref{sec:construction}).}
    Partitioning $(4,15)$ over $\Ft$ into two $7$-slot, $2$-slice half-blocks (rank $21/23$ each) coupled by one bridge slot yields our primary hidden-$4$-LUT gate $\Ghid$ ($572$b, all $2^{16}$ truth tables) and its public-parity specialization $\Gpub$ ($561$b, $2^{15}$ same-parity tables and single-layer $128$-bit $4$-$\AND$), cutting wire size by $31.5\%\text{--}32.8\%$ and main slots by $50\%$ over~\cite{liu2026linear} (Table~\ref{tab:headline}), alongside a feasibility map of alternative slice partitions.
    \item \emph{Self-contained circuit-level security under shared $\Delta$ (\S\ref{sec:security}).}
    We prove $\mathsf{prv.sim}$ and $\mathsf{oblv.sim}$ in the programmable ROM (Theorem~\ref{thm:privacy}) and give the complete ideal-permutation H-coefficient proof right in \S\ref{sec:tccr} (Theorem~\ref{thm:tccr-sec}) for single-call $\TCCR_K^\tau(x,\mathsf{twk}) = \pi_K(\sigma_\tau(x)\oplus\mathsf{twk})\oplus\sigma_\tau(x)$. Our $\mathrm{GF}(2^{32})$-twisted orthomorphism $\sigma_\tau$ ($\rk(\tau)=\rk(\tau+I)=32$) eliminates $4$-slice circular entropy loss without any circular-correlation assumption.
    \item \emph{Unconditional structural limits of acyclic slicing (\S\ref{sec:bounds}).}
    For arbitrary acyclic dependencies $d_j\ne 0$, we prove: (a) $r/s \ge (2^k-1)/k$ even for public $k$-$\AND$ (Theorem~\ref{thm:kand-lb}), locating the $k=4\to 5$ crossover vs.\ adaptive one-hot trees~\cite{heath2021onehot,heath2025tensor}; (b) multi-output $r/s \ge 2^{1-k}\!\sum_{q\ne 0}\rho_q$ (Theorem~\ref{thm:multi-lb}), ruling out $<1.5\lambda$/$\AND$ on $\AND$-chains, adders, and PRESENT/GIFT S-boxes; and (c) acyclic span invariance (Lemma~\ref{lem:span-inv}) plus $2$-plane submodularity (Theorem~\ref{thm:2plane}), giving $49/12\,\lambda$ ($K_3$), $89/16\,\lambda$ ($C_4$), $85/12\,\lambda$ (Keccak $\chi$), and $821/96\,\lambda$ ($C_6$) and proving $s=2$ optimality of Three Halves on these cycles.
    \item \emph{Hardware-AES engine, WAN-RTT streaming, and compiler boundary (\S\ref{sec:bench}).}
    Precomputed $\ker(N)$-absorbed $64$\,B LUTs ($86.1$\,KB $\Garble$, up to $128.5$\,KB $\Eval$) yield $46.7\text{--}52.3$\,ns evaluation ($122.6$M/s on $8$ cores) and $108.6\text{--}129.3$\,ns garbling on ARMv8-AES (plus verified x86-64 AES-NI compilation). On round-pipelined $10$-round hidden FIPS-197 AES-128~\cite{nist2001aes} over WAN-RTT POSIX sockets, $\Ghid$ ($251.7$\,KB) beats all identically engineered hidden baselines by $1.25\times\text{--}9.7\times$ ($1.44\times\text{--}2.34\times$ on $16$-block streams). Theorem~\ref{thm:affine-nf} pins down the compiler boundary: two-layer $2$-$\AND\to 3$-LUT ($521\text{--}523$b) covers $100\%$ of public odd $4$-LUTs under $129$-bit alignment ($3$-LUT$\to 2$-$\AND$ covers $56.25\%$), while hidden $4$-LUTs rely on native $\Ghid$/$\Gpub$.
\end{enumerate}

\paragraph{Scope.}
As in~\cite{zahur2015two,rosulek2021three,liu2026linear}, table sizes report tightly packed gate ciphertexts (excluding input OT, circuit topology, and malicious-security overhead). Our formal proofs cover semi-honest privacy ($\mathsf{prv.sim}$) and obliviousness ($\mathsf{oblv.sim}$) for fixed inputs; authenticity and malicious-protocol compatibility are discussed in \S\ref{sec:prelim} and \S\ref{sec:security}. We do not compare directly against lattice-based garbling~\cite{bitgc2024} or asymptotic batched ROM constructions~\cite{li2026packed}.

\section{Preliminaries and Security Model}
\label{sec:prelim}

\subsection{Garbling Scheme Syntax and Privacy}

Following Bellare, Hoang, and Rogaway~\cite{bellare2012foundations}, a projective garbling scheme is a tuple of PPT algorithms $(\mathsf{Gb}, \mathsf{En}, \mathsf{Ev}, \mathsf{De})$:
\begin{itemize}
    \item $\mathsf{Gb}(1^\lambda, C) \to (\tilde{C}, e, d)$ takes a security parameter $\lambda$ and Boolean circuit $C$, outputting a garbled circuit $\tilde{C}$, input encoding information $e$, and output decoding table $d$.
    \item $\mathsf{En}(e, x) \to X$ maps an input $x\in\Ft^n$ to active wire labels $X$.
    \item $\mathsf{Ev}(\tilde{C}, X) \to Y$ deterministically evaluates $\tilde{C}$ on $X$.
    \item $\mathsf{De}(d, Y) \to y$ decodes $Y$ to circuit output $y=C(x)$.
\end{itemize}
Correctness requires $\mathsf{De}(d, \mathsf{Ev}(\tilde{C}, \mathsf{En}(e,x))) = C(x)$ for all $(C,x)$. For a side-information function $\Phi$, the standard security notions are:
\begin{itemize}
    \item \emph{Privacy ($\mathsf{prv.sim}$):} A PPT simulator $\Sim_{\mathrm{prv}}(1^\lambda,\Phi(C),C(x))$ reproduces $(\tilde{C}, X, d)$ up to negligible advantage.
    \item \emph{Obliviousness ($\mathsf{oblv.sim}$):} A PPT simulator $\Sim_{\mathrm{oblv}}(1^\lambda,\Phi(C))$ reproduces $(\tilde{C}, X)$ without $d$ or $C(x)$.
    \item \emph{Authenticity ($\mathsf{auth}$):} Given $(\tilde{C}, X)$, no PPT adversary outputs $\hat{Y}\ne\mathsf{Ev}(\tilde{C},X)$ with $\mathsf{De}(d,\hat{Y})\ne\bot$.
\end{itemize}
Theorems~\ref{thm:privacy} and~\ref{thm:tccr-sec} establish $\mathsf{prv.sim}$ and $\mathsf{oblv.sim}$ under a shared $\Delta$. Authenticity can be added in the standard way via hashed output decoding tables $d_w=(H_{\mathrm{dec}}(Y_w^0), H_{\mathrm{dec}}(Y_w^1))$ (one AES call per circuit output wire, leaving internal gates unchanged~\cite{bellare2012foundations}), while malicious 2PC protocols such as Dual Execution or Cut-and-Choose supply their own outer-protocol proofs. For public-gate circuits, $\Phi(C)=C$; for hidden $4$-LUT circuits, $\Phi(C)$ reveals only the circuit topology while concealing every $16$-bit truth table (in public-parity mode, $\Phi(C)$ also reveals $\wt(g)\bmod 2$).

\subsection{Free-XOR and Acyclic Linear Slicing}

All additions over $\Ft$ denote bitwise $\XOR$ ($+$). Under Free-$\XOR$ with label width $\lambda$ (default $\lambda=128$), the garbler samples a uniform odd global offset $\Delta \in \{0,1\}^\lambda$ ($\lsb(\Delta)=1$). Each wire $i \in [k]$ carries color-$0$ label $A_i(0)$ with $\lsb(A_i(0))=0$ and color-$1$ label $A_i(1)=A_i(0)+\Delta$. If wire $i$ carries semantic bit $x_i$ with secret color shift $a_i\in\Ft$, its active color is $p_i = x_i + a_i$ and its active label is $A_i(p_i)=A_i(0)+p_i\Delta$. A target function $F:\Ft^k\to\Ft^m$ induces the color-permuted truth table $g(p)=F(p+a)$; for a hidden gate, $g\in\mathcal{F}$ ranges over the hidden function family $\mathcal{F}$.

Following~\cite{liu2026linear}, we partition each $\lambda$-bit wire label into $s$ equal slices of $w=\lambda/s$ bits ($w=32$ for $s=4,\lambda=128$). Let $W=\Ft^{ms}$, identify functions $f:\Ft^k\to W$ with vectors in $W^{2^k}\cong\Ft^{2^k ms}$, let $I_{ms}$ be the $ms$ constant basis functions $p\mapsto e_u$, and let $X_i$ denote pointwise multiplication by the $i$-th color bit $p_i$.

An \emph{acyclic linear-slicing specification} with $r$ main-table slots is a sequence $(\ell_j, c_j, d_j)_{j=0}^{r-1}$ with $\ell_j\in\Ft^k\setminus\{0\}$, $c_j\in\Ft^{ms}$, and acyclic dependency mask $d_j\in\Ft^j$, defining recursively:
\begin{equation}
\label{eq:slot-rec}
\begin{aligned}
B_j(p) &= c_j + \sum_{u<j} d_{j,u} F_u(p),\qquad F_j(p) = \ell_j(p) B_j(p),\\
h_{j,1} &= F_j,\qquad h_{j,0} = B_j + F_j.
\end{aligned}
\end{equation}
At color $p$, the evaluator computes $\bigoplus_{i:(\ell_j)_i=1} A_i(p_i)$ with color $b_{\mathrm{vis}}(p,j)=\ell_j(p)$, obtaining reply $H_{j,b_{\mathrm{vis}}}$ while $H_{j,b_{\mathrm{hid}}}$ ($b_{\mathrm{hid}}=1+\ell_j(p)$) stays hidden; note that $h_{j,b_{\mathrm{hid}}}(p)=0$ identically at point $p$. Let $V=[I_{ms}, F_0,\dots,F_{r-1}]$, $S=\im(V)$, and $P:W^{2^k}\to Q:=W^{2^k}/S$.

For a single-output gate ($m=1$, $W=\Ft^s$), the garbler selects control columns $R=(R_{i,t})_{i\in[k],t\in[s]}\in S^{ks}$ to satisfy
\begin{equation}
\label{eq:label-eq}
D_0 + \sum_{j=0}^{r-1} F_j(p) Z_j = \sum_{j,b} h_{j,b}(p) H_{j,b} + \sum_{i=0}^{k-1} R_i(p) A_i(p_i) + g(p)\Delta,
\end{equation}
where $D_0\in(\Ft^w)^s$ is the base output label and $Z_0,\dots,Z_{r-1}\in\Ft^w$ are the $r$ main ciphertexts ($rw=\frac{r}{s}\lambda$ bits). Since $I_s, h_{j,b}, R_{i,t}\in S$,~\eqref{eq:label-eq} holds iff the $\Delta$-slice coefficients lie in $S$, i.e., $N(R)=\gamma(g)$ in $Q^{\oplus s}$, where
\begin{equation}
\label{eq:ctrl-eq}
N(R) = \Bigl(P\Bigl(\sum_{i=0}^{k-1} X_i R_{i,t}\Bigr)\Bigr)_{t=0}^{s-1},\quad
\gamma(g) = \bigl(P(g\cdot e_t)\bigr)_{t=0}^{s-1}.
\end{equation}

Fix a public base table $g_0\in\mathcal{F}$ and target space $T=\spn\{\gamma(g+g_0):g\in\mathcal{F}\}\subseteq Q^{\oplus s}$. Pad class $a=2j+b\in[2r]$ generates local syndrome space $W_a^{\oplus s}$, where $W_a=\spn\{P(X_i h_{j,b}):i\in[k]\}$ ($\dim W_a\le k-1$ since $\ell_j h_{j,b}\in S$). At color $p$, let $\mathcal{U}(p)=\{2j+b_{\mathrm{hid}}(p,j):j\in[r]\}$ and $M_p=\sum_{a\in\mathcal{U}(p)} W_a^{\oplus s}$. Compressing control messages to a subspace $D\subseteq Q^{\oplus s}$ requires four algebraic invariants:
\begin{enumerate}
    \item \emph{Main-table full rank:} $\rk(V)=s+r$, and the hidden matrix $[I_s,\{h_a\}_{a\in\mathcal{U}(p)}]$ has rank $s+r$ for every $p\in\Ft^k$.
    \item \emph{Control-syndrome coverage:} $T\subseteq D$ is closed under per-pad decomposition across $M_p$ ($D_{\mathrm{init}}=D_{\mathrm{closed}}$).
    \item \emph{Uniform-$z$ hiding:} Setting $U_a=N(L_a)$ where $L_a=\{q\in\spn\{\text{col}_{i,t}(h_a)\}:N(q)\in D\}$, uniform-$z$ simulation requires $E_p := \sum_{a\in\mathcal{U}(p)} U_a = D$ for every $p\in\Ft^k$.
    \item \emph{Full homogeneous control kernel:} With $L_0=\sum_{a=0}^{2r-1} L_a$ and fixed right inverses $J_0, J$ of $N$, sampling random pads $h\in L_0$ sets
    \begin{equation}
    \label{eq:z-and-R}
    z = \gamma(g+g_0) + N(h) \in D,\qquad R = J_0\gamma(g_0) + h + Jz.
    \end{equation}
    Full uniformity of $R$ over $\{R':N(R')=\gamma(g)\}$ holds when $K=\{q+JN(q):q\in L_0\}\subseteq\ker N$ reaches $\dim(\ker N)=ks(s+r)-\dim(\im N)$ and full local rank $ks^2$ at every $p\in\Ft^k$.
\end{enumerate}

\section{Native Binary \texorpdfstring{$(4,15)$}{(4,15)} Slicing via \texorpdfstring{$7+7+1$}{7+7+1} Block Decoupling}
\label{sec:construction}

At $k=4, m=1, s=4, r=15$, the linear constraints are tight: $\dim S = 19$, $\dim Q = 15\cdot 4 - 15 = 45$, and each of the $15$ hidden slots supplies at most $k-1=3$ syndromes per slice ($15\cdot 3 = 45 = \dim Q$). Consequently, $Q^{\oplus 4} = \bigoplus_{a\in\mathcal{U}(p)} W_a^{\oplus 4}$ is a direct sum of $15$ subspaces of dimension $12$ each ($\dim Q^{\oplus 4}=180$).

A bit-sliced search over $\Ft^4\to\Ft^4$ (packing each function into a $64$-bit word) confirms that unstructured full-rank binary $(4,15)$ matrices exist over $\Ft$, already halving the hash slots ($30\to 15$) and quotient dimension ($360\to 180$) relative to~\cite{liu2026linear}. However, dense slice mixing pushes $\dim D_{\mathrm{closed}}$ to $155\text{--}170$ bits ($635\text{--}650$ bits total), still exceeding Three Halves. The direct-sum decomposition explains why:

\begin{lemma}[Per-Slot Closed Control Decomposition]
\label{lem:pad-sum}
For any full-rank binary $(4,15)$ matrix and closed $D\subseteq Q^{\oplus 4}$ satisfying $E_p=D$ at all $p\in\Ft^4$,
\[
    \dim D = \sum_{j=0}^{14} \dim\bigl(D \cap W_{2j+b_{\mathrm{hid}}(p,j)}^{\oplus 4}\bigr) \qquad (\forall p\in\Ft^4).
\]
\end{lemma}
\begin{proof}
Since $Q^{\oplus 4}=\bigoplus_{a\in\mathcal{U}(p)} W_a^{\oplus 4}$ and $U_a = D\cap W_a^{\oplus 4}$, $D=E_p$ is a direct sum $D=\bigoplus_{a\in\mathcal{U}(p)}(D\cap W_a^{\oplus 4})$.
\end{proof}

Each summand lies in $\{0,\dots,12\}$. In an unstructured matrix, cross-slice mixing drives most slots to $10\text{--}12$, giving $\dim D\approx 160$. To bring $\dim D < 96$ (below $3\times 192=576$ bits), slots must decouple across slice pairs so that most slots touch only $2$ of the $4$ slices, capping their local contribution near $6$.

\subsection{The \texorpdfstring{$7+7+1$}{7+7+1} Architecture and Half-Block Composition}

A standalone $2$-slice block ($s'=2$) on $k=4$ inputs requires $r'\ge\frac{15}{4}\cdot 2 = 7.5$ slots by Theorem~\ref{thm:kand-lb}, so $7$ slots fall short by half a slot. Pairing two $7$-slot half-blocks leaves a combined deficit of exactly one slot ($7.5+7.5=15=7+7+1$):

\begin{definition}[$7+7+1$ Block-Decoupled Matrix]
A $(4,15)$ specification $(\ell_j,c_j,d_j)_{j=0}^{14}$ is \emph{$7+7+1$ block-decoupled} if:
(i) \emph{Block~A} (slots $0..6$) uses $c_j\in\{1,2,3\}$ (slices $\{0,1\}$) and $\supp(d_j)\subseteq\{0..j-1\}$;
(ii) \emph{Block~B} (slots $7..13$) uses $c_j\in\{4,8,12\}$ (slices $\{2,3\}$) and $\supp(d_j)\subseteq\{7..j-1\}$; and
(iii) \emph{Bridge} (slot $14$) has $c_{14}\in\Ft^4\setminus\{0\}$ and couples both blocks.
\end{definition}

\begin{figure}[t]
\centering
\resizebox{\columnwidth}{!}{%
\begin{tikzpicture}[
  font=\footnotesize,
  arr/.style={-{Stealth[length=1.7mm]}, thick},
  cell/.style={draw=black!25, very thin},
]
  \def\ux{0.05}
  \def\uy{0.30}
  \def\udx{0.13}
  \def\udy{0.38}
  \node[font=\scriptsize\bfseries, align=center] at ({\ux + 7.5*\udx}, {\uy + 4*\udy + 0.28}) {Unstructured $(4,15)$};
  \foreach \r in {0,1,2,3} {
    \foreach \c in {0,...,14} {
      \pgfmathtruncatemacro{\mix}{mod(7*\c + 5*\r + 3, 11)}
      \ifnum\mix<3
        \fill[red!18] ({\ux + \c*\udx}, {\uy + (3-\r)*\udy}) rectangle ++(\udx, \udy);
      \else
        \fill[red!42] ({\ux + \c*\udx}, {\uy + (3-\r)*\udy}) rectangle ++(\udx, \udy);
      \fi
      \draw[red!25!black!20, ultra thin] ({\ux + \c*\udx}, {\uy + (3-\r)*\udy}) rectangle ++(\udx, \udy);
    }
  }
  \draw[red!55!black, semithick] (\ux, \uy) rectangle ({\ux + 15*\udx}, {\uy + 4*\udy});
  \node[font=\scriptsize, text=red!65!black, align=center] at ({\ux + 7.5*\udx}, -0.02) {All $4$ slices mixed\\$10\text{--}12$ b/slot ($\dim D{\approx}160$b)};

  \fill[blue!45] (0.05, -0.52) rectangle ++(0.18, 0.14);
  \draw[cell] (0.05, -0.52) rectangle ++(0.18, 0.14);
  \node[font=\tiny, anchor=west] at (0.25, -0.45) {Direct $c_j$};
  \fill[blue!16] (1.12, -0.52) rectangle ++(0.18, 0.14);
  \draw[cell] (1.12, -0.52) rectangle ++(0.18, 0.14);
  \node[font=\tiny, anchor=west] at (1.32, -0.45) {Via $d_j$};

  \draw[-{Stealth[length=2.1mm]}, very thick, black!70] (2.14, {\uy + 2*\udy}) -- (2.82, {\uy + 2*\udy});
  \node[font=\scriptsize\bfseries, above] at (2.48, {\uy + 2*\udy + 0.04}) {$7{+}7{+}1$};
  \node[font=\scriptsize, below] at (2.48, {\uy + 2*\udy - 0.04}) {decouple};

  \def\mx{3.45}
  \def\my{0.30}
  \def\dx{0.42}
  \def\dy{0.38}
  \def\bgap{0.14}
  \pgfmathsetmacro{\bx}{\mx + 14*\dx + \bgap}

  \foreach \r/\lbl in {0/$e_0$, 1/$e_1$, 2/$e_2$, 3/$e_3$} {
    \node[font=\scriptsize, anchor=east] at ({\mx - 0.05}, {\my + (3-\r+0.5)*\dy}) {\lbl};
  }
  \draw[blue!65!black, thick] ({\mx - 0.44}, {\my + 2.08*\dy}) -- ({\mx - 0.51}, {\my + 2.08*\dy}) -- ({\mx - 0.51}, {\my + 3.92*\dy}) -- ({\mx - 0.44}, {\my + 3.92*\dy});
  \draw[orange!80!black, thick] ({\mx - 0.44}, {\my + 0.08*\dy}) -- ({\mx - 0.51}, {\my + 0.08*\dy}) -- ({\mx - 0.51}, {\my + 1.92*\dy}) -- ({\mx - 0.44}, {\my + 1.92*\dy});

  \fill[gray!5] ({\mx}, {\my}) rectangle ({\mx + 7*\dx}, {\my + 2*\dy});
  \fill[gray!5] ({\mx + 7*\dx}, {\my + 2*\dy}) rectangle ({\mx + 14*\dx}, {\my + 4*\dy});
  \node[font=\scriptsize, text=gray!75!black] at ({\mx + 3.5*\dx}, {\my + 1.38*\dy}) {$\mathbf{0}$\ (no $\{e_2,e_3\}$)};
  \node[font=\tiny, text=blue!70!black] at ({\mx + 3.5*\dx}, {\my + 0.58*\dy}) {$Q_A{=}23,\ M_p^A{=}21$ (\textcolor{red!70!black}{gap $2$})};
  \node[font=\scriptsize, text=gray!75!black] at ({\mx + 10.5*\dx}, {\my + 3.55*\dy}) {$\mathbf{0}$\ (no $\{e_0,e_1\}$)};
  \node[font=\tiny, text=orange!80!black] at ({\mx + 10.5*\dx}, {\my + 2.92*\dy}) {$Q_B{=}23,\ M_p^B{=}21$ (\textcolor{red!70!black}{gap $2$})};

  \foreach \c/\r in {0/0, 1/0, 1/1, 2/1, 3/1, 4/0, 5/1, 6/1} {
    \fill[blue!45] ({\mx + \c*\dx}, {\my + (3-\r)*\dy}) rectangle ++(\dx, \dy);
  }
  \foreach \c/\r in {2/0, 4/1, 5/0, 6/0} {
    \fill[blue!16] ({\mx + \c*\dx}, {\my + (3-\r)*\dy}) rectangle ++(\dx, \dy);
  }

  \foreach \c/\r in {7/2, 8/3, 9/2, 9/3, 10/2, 10/3, 11/3, 12/3, 13/2, 13/3} {
    \fill[orange!55] ({\mx + \c*\dx}, {\my + (3-\r)*\dy}) rectangle ++(\dx, \dy);
  }
  \foreach \c/\r in {11/2, 12/2} {
    \fill[orange!20] ({\mx + \c*\dx}, {\my + (3-\r)*\dy}) rectangle ++(\dx, \dy);
  }

  \foreach \c in {0,...,6} {
    \foreach \r in {0,1} {
      \draw[cell] ({\mx + \c*\dx}, {\my + (3-\r)*\dy}) rectangle ++(\dx, \dy);
    }
  }
  \foreach \c in {7,...,13} {
    \foreach \r in {2,3} {
      \draw[cell] ({\mx + \c*\dx}, {\my + (3-\r)*\dy}) rectangle ++(\dx, \dy);
    }
  }

  \draw[black!35, thin] ({\mx}, {\my}) rectangle ({\mx + 14*\dx}, {\my + 4*\dy});
  \draw[blue!70!black, thick] ({\mx}, {\my + 2*\dy}) rectangle ({\mx + 7*\dx}, {\my + 4*\dy});
  \draw[orange!80!black, thick] ({\mx + 7*\dx}, {\my}) rectangle ({\mx + 14*\dx}, {\my + 2*\dy});

  \draw[violet!85!black, very thick] ({\mx + 3*\dx}, {\my + 2*\dy}) rectangle ++(\dx, \dy);
  \draw[violet!85!black, very thick] ({\mx + 8*\dx}, {\my + 0*\dy}) rectangle ++(\dx, \dy);

  \foreach \r in {0,2,3} {
    \fill[violet!50] ({\bx}, {\my + (3-\r)*\dy}) rectangle ++(\dx, \dy);
  }
  \fill[violet!18] ({\bx}, {\my + 2*\dy}) rectangle ++(\dx, \dy);
  \foreach \r in {0,1,2,3} {
    \draw[cell] ({\bx}, {\my + (3-\r)*\dy}) rectangle ++(\dx, \dy);
  }
  \draw[violet!85!black, thick] ({\bx}, {\my}) rectangle ++(\dx, {4*\dy});

  \foreach \c in {0,...,13} {
    \node[font=\tiny, inner sep=1pt] at ({\mx + (\c+0.5)*\dx}, {\my + 4*\dy + 0.13}) {\c};
  }
  \node[font=\tiny\bfseries, text=violet!85!black, inner sep=1pt] at ({\bx + 0.5*\dx}, {\my + 4*\dy + 0.13}) {14};

  \draw[blue!70!black, semithick] ({\mx + 0.04}, {\my + 4*\dy + 0.25}) -- ({\mx + 0.04}, {\my + 4*\dy + 0.32}) -- ({\mx + 7*\dx - 0.04}, {\my + 4*\dy + 0.32}) -- ({\mx + 7*\dx - 0.04}, {\my + 4*\dy + 0.25});
  \node[font=\scriptsize\bfseries, text=blue!70!black, above] at ({\mx + 3.5*\dx}, {\my + 4*\dy + 0.32}) {Block A ($7$ slots, $\{e_0,e_1\}$)};

  \draw[orange!80!black, semithick] ({\mx + 7*\dx + 0.04}, {\my + 4*\dy + 0.25}) -- ({\mx + 7*\dx + 0.04}, {\my + 4*\dy + 0.32}) -- ({\mx + 14*\dx - 0.04}, {\my + 4*\dy + 0.32}) -- ({\mx + 14*\dx - 0.04}, {\my + 4*\dy + 0.25});
  \node[font=\scriptsize\bfseries, text=orange!80!black, above] at ({\mx + 10.5*\dx}, {\my + 4*\dy + 0.32}) {Block B ($7$ slots, $\{e_2,e_3\}$)};

  \node[font=\scriptsize\bfseries, text=violet!85!black, above] at ({\bx + 0.5*\dx}, {\my + 4*\dy + 0.32}) {Br};

  \draw[arr, violet!85!black] ({\mx + 3.5*\dx}, {\my + 2*\dy}) -- ({\mx + 14*\dx + 0.04}, {\my + 2*\dy}) -- ({\mx + 14*\dx + 0.04}, {\my + 2.5*\dy}) -- ({\bx}, {\my + 2.5*\dy});
  \node[font=\tiny\bfseries, text=violet!85!black, fill=gray!5, inner sep=1pt] at ({\mx + 10.5*\dx}, {\my + 2.26*\dy}) {bridge tap $F_3$ (slot 3)};

  \draw[arr, violet!85!black] ({\mx + 8.5*\dx}, {\my}) -- ({\mx + 8.5*\dx}, {\my - 0.22}) -| ({\bx + 0.5*\dx}, {\my});
  \node[font=\tiny\bfseries, text=violet!85!black, fill=white, inner sep=1pt] at ({\mx + 11.4*\dx}, {\my - 0.22}) {bridge tap $F_8$ (slot 8)};

  \node[draw=violet!75!black, fill=violet!6, rounded corners=2pt, font=\scriptsize, align=center, inner sep=2.5pt] at ({\mx + 7.6*\dx}, -0.36) {\textbf{Bridge $F_{14}$:}\ $Q\!:\!46{\to}45$,\ $M_p\!:\!21{+}21{+}3{=}\mathbf{45}$ $\Rightarrow$ $\dim D{=}\mathbf{81}$b ($\Gpub$)\,/\,$\mathbf{92}$b ($\Ghid$)};
\end{tikzpicture}%
}
\caption{Exact $4\times 15$ slice-support matrix of $7+7+1$ ($\Ghid$) vs.\ unstructured $(4,15)$ slicing. Two $2\times 7$ zero quadrants isolate Block~A and Block~B, while bridge slot $F_{14}$ (tapping $F_3,F_8$) spans all $4$ slices to reduce $Q:46\to 45$ and add $3$ syndromes ($M_p:42\to 45$), closing both cokernels.}
\Description{Comparison of unstructured 4x15 slice mixing (155 to 170 control bits) with our 7+7+1 block-diagonal 4-slice by 15-slot matrix for G_hid, showing Block A on slices e0,e1, Block B on slices e2,e3, two 2x7 zero quadrants with 21/23 syndrome gaps, and Bridge slot 14 tapping slots 3 and 8 via non-crossing paths to close both 2-dimensional cokernels.}
\label{fig:block771}
\end{figure}
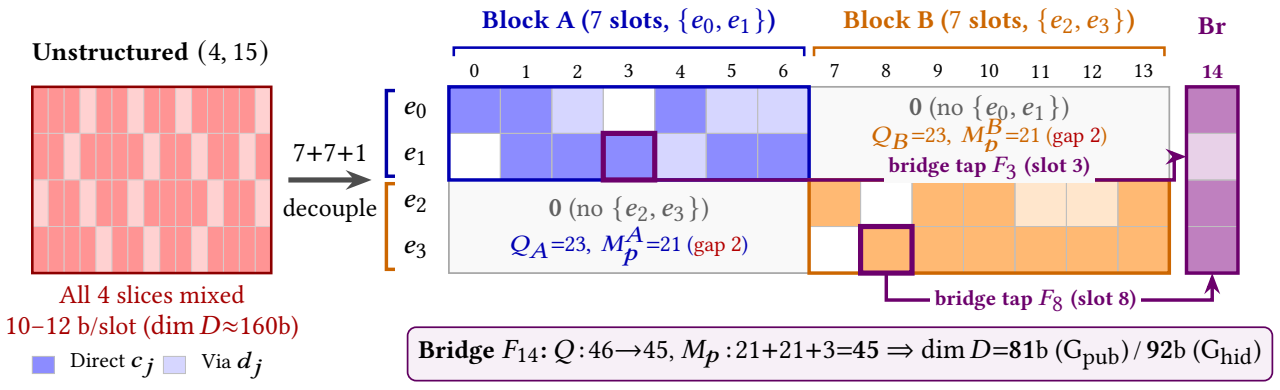

\begin{proposition}[Half-Block Factorization]
\label{prop:factor}
A $7+7+1$ matrix attains full rank ($\rk V=19$, hidden main rank $19$, $\dim M_p^{(1)}=45$ at all $p\in\Ft^4$) only if, letting $(c_A,d_A)$ and $(c_B,d_B)$ be the projections of slot~$14$ onto slices $\{0,1\}$ and $\{2,3\}$, both $2$-slice subsystems satisfy:
(1) without the bridge, $\rk(V_A^{(7)})=9$, hidden main rank $9$, and $\dim M_p(A^{(7)})=21$ (of $23$) at all $p$;
(2) with half-bridge $(\ell_{14},c_A,d_A)$, $\rk(V_A^{(8)})=10$, hidden main rank $10$, and $\dim M_p(A^{(8)})=22$ (of $22$) at all $p$ (and identically for $B$).
\end{proposition}
\begin{proof}
Projecting onto slices $\{0,1\}$ annihilates Block~B ($7$ slots). Any dependency among the $9$ columns of $V_A^{(7)}$ or its $21$ hidden syndromes at $p$ lifts to a dependency in the full $4$-slice system, violating rank $19$ (resp.\ $45$). Conversely, projecting $M_p^{(1)}=Q$ (dim $45$) onto $Q_A^{(8)}=(\Ft^2)^{16}/\im(V_A^{(8)})$ (dim $22$) is surjective and lands in $M_p(A^{(8)})$, forcing $\dim M_p(A^{(8)})=22$.
\end{proof}

\paragraph{Two-Stage $\mathrm{GL}_4(\Ft)$-Normalized Composition.}
Proposition~\ref{prop:factor} splits the $15$-slot search into two stages:
\begin{enumerate}
    \item \emph{Half-block discovery:} Packing each $2$-slice function $\Ft^4\to\Ft^2$ into a $32$-bit word, simulated annealing finds $7$-slot half-blocks satisfying condition~(1) in roughly $5$\,ms per block. We then enumerate sparse half-bridges $(\ell_{14}, c_A, d_A)$ satisfying condition~(2) and apply $M\in\mathrm{GL}_4(\Ft)$ to the linear forms $\ell_j$ so that every half-block is normalized to $\ell_{14}=(1,1,1,1)$ (mask $15$).
    \item \emph{Stabilizer pairing and local descent:} Because all normalized half-blocks share $\ell_{14}=15$, any pair $(A,\mathrm{hb}_A)$ and $(B,\mathrm{hb}_B)$ can be coupled via any $M$ in the stabilizer $\mathrm{Stab}_{\mathrm{GL}_4(\Ft)}(15)$ (order $1{,}344$) without disturbing half-block validity. Checking coupled $4$-slice rank $45$ takes about $5\,\mu$s per pair, screening over $10^6$ valid $(4,15)$ matrices in under a minute. The lowest-$D_{\mathrm{closed}}$ candidates then undergo Distance-1 and unrestricted Distance-2 steepest descent over all $390$ single-slot moves.
\end{enumerate}

\subsection{Explicit Constructions \Gpub{} and \Ghid{}}

Writing each slot as an integer bitmask triple $(\ell_j, c_j, d_j)$ (bit $i$ of $\ell_j$ selects input $x_i$; bit $t$ of $c_j$ selects slice $t$; bit $u$ of $d_j$ selects slot $u$; full slot parameters appear in Appendix~\ref{app:matrices}), our two constructions are:
\begin{itemize}
    \item $\Gpub$ (public parity / $4$-$\AND$: $D_{\mathrm{closed}}=81$ bits, total $561$ bits; fully hidden: $D_{\mathrm{closed}}=98$ bits, total $578$ bits):
    \begin{align*}
    \text{A:}\;& (12,2,0),\,(13,1,0),\,(15,1,1),\,(4,3,2),\\
               & (11,2,2),\,(10,3,5),\,(5,2,4),\\
    \text{B:}\;& (4,4,0),\,(5,8,0),\,(9,12,256),\,(13,12,128),\\
               & (3,8,128),\,(15,8,512),\,(12,12,2176),\\
    \text{Br:}\;& (15,13,264).
    \end{align*}
    \item $\Ghid$ (fully hidden, all $2^{16}$ tables: $D_{\mathrm{closed}}=92$ bits, total $572$ bits; public parity: $D_{\mathrm{closed}}=86$ bits, total $566$ bits):
    \begin{align*}
    \text{A:}\;& (1,1,0),\,(13,3,1),\,(7,2,1),\,(9,2,0),\\
               & (11,1,8),\,(2,2,3),\,(15,2,16),\\
    \text{B:}\;& (2,4,0),\,(5,8,0),\,(4,12,256),\,(8,12,128),\\
               & (14,8,128),\,(15,8,512),\,(1,12,2176),\\
    \text{Br:}\;& (15,13,264).
    \end{align*}
\end{itemize}

\begin{figure}[t]
\centering
\resizebox{\columnwidth}{!}{%
\begin{tikzpicture}[xscale=0.52, yscale=0.22]
  \draw[gray!25, very thin] (0,0) grid[xstep=1, ystep=2] (15,12);
  \draw[->, thick] (0,0) -- (15.5,0) node[right, font=\scriptsize] {Slot $j$};
  \draw[->, thick] (0,0) -- (0,13.2) node[above, font=\scriptsize] {$\dim(D\cap W_a^{\oplus 4})$};
  \draw[red!60!black, dashed, thin] (0,6) -- (15,6) node[right, font=\tiny] {$2$-slice cap ($6$)};
  \foreach \y in {0,2,4,6,8,10,12}
    \draw (0.12,\y) -- (-0.12,\y) node[left, font=\tiny] {\y};
  \foreach \x in {0,...,14}
    \node[below, font=\tiny] at (\x+0.5, 0) {\x};
  \draw[gray!60, densely dotted] (7,0) -- (7,12.5);
  \draw[gray!60, densely dotted] (14,0) -- (14,12.5);
  \node[font=\tiny, gray!70!black] at (3.5, 12.6) {Block A (0--6)};
  \node[font=\tiny, gray!70!black] at (10.5, 12.6) {Block B (7--13)};
  \node[font=\tiny, gray!70!black] at (14.5, 12.6) {Br};
  \foreach \j/\va/\vb in {0/8/8, 1/8/7, 2/7/5, 3/7/8, 4/5/7, 5/6/4, 6/6/4, 7/6/8, 8/6/8, 9/6/7, 10/4/5, 11/6/7, 12/3/4, 13/2/4, 14/1/6} {
    \fill[blue!70!black] (\j+0.12, 0) rectangle (\j+0.48, \va);
    \fill[teal!70!white] (\j+0.52, 0) rectangle (\j+0.88, \vb);
  }
  \node[draw, fill=white, rounded corners=1.5pt, font=\tiny, anchor=north east] at (14.9, 11.9) {
    \textcolor{blue!70!black}{\rule{0.7em}{0.6em}} $\Gpub$ ($81$b) \;\;
    \textcolor{teal!70!white}{\rule{0.7em}{0.6em}} $\Ghid$ ($92$b)
  };
\end{tikzpicture}%
}
\caption{Per-slot closed control dimension (Lemma~\ref{lem:pad-sum}) for $\Gpub$ (public parity, $81$b) and $\Ghid$ (fully hidden, $92$b), compared with the $12$/slot ceiling ($180$b unstructured). In $\Gpub$, every Block~B slot stays $\le 6$ and the bridge needs $1$ bit.}
\Description{Grouped bar chart across slots 0 to 14 comparing per-slot control dimensions of G_pub (total 81 bits, Block B all at most 6, Bridge 1) and G_hid (total 92 bits, balanced 43+43+6).}
\label{fig:slot-bars}
\end{figure}
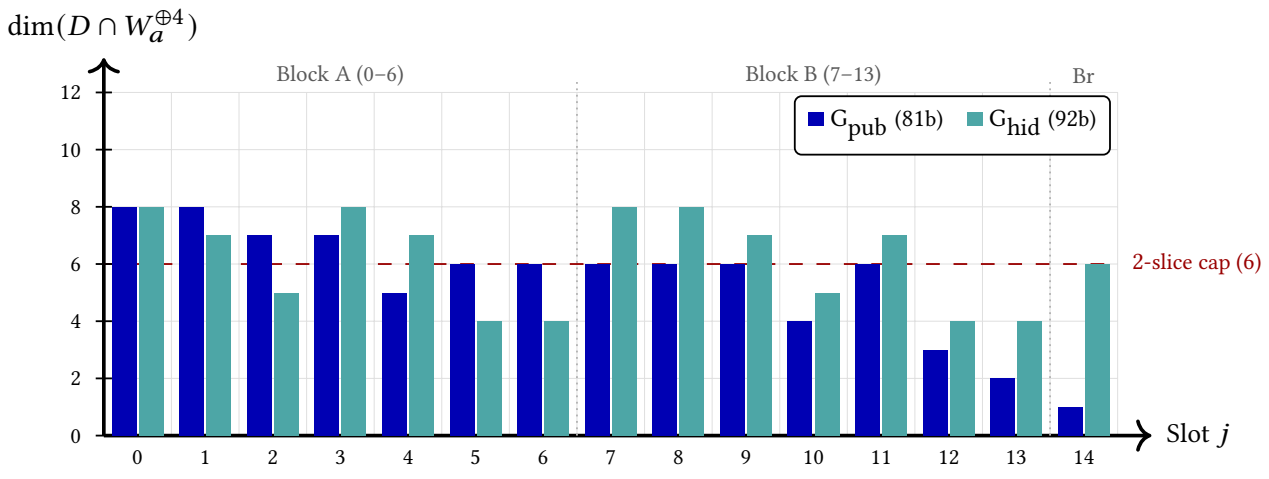

\paragraph{Why Control Compression Reaches $81$ and $92$ Bits.}
Both specifications are sparse, with $14$ dependency bits total across all $15$ slots (fewer than $1$ dependency per slot on average), and both share the same bridge slot:
\[
    F_{14}(p) = (p_0+p_1+p_2+p_3)\bigl((e_0+e_2+e_3) + F_3(p) + F_8(p)\bigr)
\]
($\ell_{14}=15$, $c_{14}=13=\texttt{1101}_2$, $d_{14}=264=2^3+2^8$), tapping one slot from Block~A (slot~$3$) and one from Block~B (slot~$8$). Because Block~A and Block~B each leave a $2$-dimensional syndrome cokernel ($21$ of $23$), adjoining $F_{14}$ lowers total quotient dimension by $1$ ($23+23\to 45$) while contributing $3$ linearly independent hidden syndromes ($21+21+3=45$) that span the surviving cokernels of both half-blocks. Figure~\ref{fig:slot-bars} shows the resulting per-slot dimensions from Lemma~\ref{lem:pad-sum}:
\begin{itemize}
    \item \emph{Public-parity vs.\ fully-hidden targets.} Modulo constants, the $2^{16}$ truth tables on $\Ft^4$ span a $15$-dimensional space: $14$ non-constant monomials of degree $\le 3$ (the public-parity space $T_{\mathrm{pub}}$, where $\wt(g)\equiv\wt(g_0)\pmod 2$) plus the degree-$4$ monomial $x_0x_1x_2x_3$. Lifting to $4$ slices means $T_{\mathrm{pub}}\bmod S$ and $T_{\mathrm{hid}}\bmod S$ differ by at most $4$ degree-$4$ directions, but closure under $M_p$ amplifies cross-block leakage whenever degree-$4$ targets project into both blocks.
    \item \emph{Degree-$4$ insulation in $\Gpub$ ($81$ bits).} With symmetric half-block slot degrees $[1,1,2,2,2,3,3]$ and a degree-$3$ bridge ($\deg F_3=2$, $\deg F_8=1$), Block~A contributes $47$ bits, Block~B contributes $33$ bits---with every Block~B slot staying at or below its $2$-slice cap of $6$---and the bridge contributes a single bit. In Block~A alone, all $32$ degree-$4$ targets $e_0 x_0x_1x_2x_3$ and $e_1 x_0x_1x_2x_3$ across the $16$ colors lie outside $M_p(A^{(7)})$, insulating the degree-$\le 3$ space $T_{\mathrm{pub}}$ of slices $\{0,1\}$ from the bridge. Adjoining degree-$4$ targets breaks this insulation and adds $17$ bits ($81\to 98$).
    \item \emph{Balanced degree-$2$ bridge in $\Ghid$ ($92$ bits).} In $\Ghid$, $\deg F_3=\deg F_8=1$, so the bridge $F_{14}$ has degree $2$. The degree-$4$ closure penalty drops to $6$ bits ($86\to 92$), giving a symmetric split of $43+43+6=92$ bits.
\end{itemize}
In both modes, the pad space $L_0=\sum_a L_a$ satisfies $\dim(L_0) = \dim(D) + \dim(\ker N)$: $205 = 81+124$ for $\Gpub$ (public parity) and $216 = 92+124$ for $\Ghid$ (fully hidden), with $\dim(L_a)\le 12$ across all $30$ pad classes (averaging $9.40$ and $10.13$ bits per pad).

\paragraph{Alternative Slice Partitions.}
Table~\ref{tab:partitions} summarizes our search over other slice partitions of $(4,15)$: $3+1$ and $1\times 4$ splits fail to reach full rank $45$ across all $16$ colors; $6+7+2$ and $6+6+3$ are feasible but incur substantial cross-block leakage ($D\ge 138$); and degree-$\le 2$ $7$-slot half-blocks cannot attain rank $21$ across all $16$ colors, so at least two degree-$3$ slots per half-block are necessary. Both $\Gpub$ and $\Ghid$ are local optima under unrestricted Distance-1 and Distance-2 descent over all $390$ single-slot edits.

\begin{table}[t]
\centering
\caption{Feasibility of alternative $(4,15)$ slice partitions and degree constraints over $\Ft$.}
\label{tab:partitions}
\resizebox{\columnwidth}{!}{%
\setlength{\tabcolsep}{4pt}
\begin{tabular}{@{}llrrl@{}}
\toprule
Architecture & Split & Min Def. & Best $D_{\mathrm{cl}}$ & Outcome \\
\midrule
Unstructured $(4,15)$ & All $4$ slices & $0$ & $122\text{--}167$ & Feasible, dense leakage \\
$3+1$ split & $11{+}3{+}1$, $9{+}3{+}3$ & $40$ & --- & Infeasible (rank $<45$) \\
$1\times 4$ split & $3^4{+}3$, $2^4{+}7$ & $64\text{--}160$ & --- & Infeasible (rank $<45$) \\
Deg-$\le 2$ half-block & $7$ slots, $2$ slices & $1{,}200$ & --- & Infeasible (deg $3$ req.) \\
Multi-bridge $2+2$ & $6{+}7{+}2$, $6{+}6{+}3$ & $0$ & $\ge 138$ & Feasible, high bridge leak \\
\textbf{Single-bridge $2+2$} & \textbf{$7+7+1$} & \textbf{$0$} & \textbf{81 / 92} & \textbf{$\Gpub$ (561b), $\Ghid$ (572b)} \\
\bottomrule
\end{tabular}%
}
\end{table}

\section{Security Analysis and Fixed-Key AES (\TCCR) Instantiation}
\label{sec:security}

\subsection{Gate-Level Protocol and Programmable-ROM Privacy}

Figure~\ref{fig:proto} gives $\Garble$ and $\Eval$ for a $4$-input gate parameterized by a precomputed plan $(V, D, \{L_a\}_{a=0}^{29}, J_0, J)$, gate identifier $\mathsf{gid}$, and oracle $\mathcal{O}$ returning $32+\dim(L_a)$ bits per query.

\begin{figure}[t]
\centering
\fbox{\begin{minipage}{0.95\columnwidth}\footnotesize
\textbf{Protocol 1: Native Binary $(4,15)$ Garbling and Evaluation}\\[2pt]
\emph{Public parameters:} Plan $(V, D, \{L_a\}_{a=0}^{29}, J_0, J)$ for $\Gpub$ or $\Ghid$; gate ID $\mathsf{gid}$; oracle $\mathcal{O}(\mathsf{twk}, X) \in \{0,1\}^{32+\dim L_a}$ (instantiated via a single fixed-key AES-128 call $\TCCR_K^\tau(X, \mathsf{twk})$ in \S\ref{sec:tccr}).\\[3pt]
\textbf{$\Garble(\{A_i(0)\}_{i=0}^3, \Delta, g)$:}
\begin{enumerate}\setlength{\itemsep}{1pt}
    \item Set $g_0 \gets \AND_4$ if public-parity mode and $\wt(g)$ odd, else $g_0\gets 0$. Set $\mathsf{syn}\gets\gamma(g+g_0)$, $\mathsf{ctrl}\gets J_0\gamma(g_0)$.
    \item For $j\in[15]$ and $b\in\{0,1\}$: set $X_{j,b} = \bigl(\bigoplus_{i\in\supp(\ell_j)} A_i(0)\bigr) + b\Delta$, $\mathsf{twk}=(\mathsf{gid}, 2j+b)$, and query $(H_{j,b}, r_{j,b})\gets\mathcal{O}(\mathsf{twk}, X_{j,b})$ ($H_{j,b}\in\{0,1\}^{32}$, $r_{j,b}\in\Ft^{\dim L_{2j+b}}$).
    \item XOR basis masks of $L_{2j+b}$ selected by $r_{j,b}$ into $\mathsf{ctrl}$ and their $N$-syndromes into $\mathsf{syn}$.
    \item Compute coordinates $z\in\Ft^{\dim D}$ of $\mathsf{syn}$ in $D$, set $\mathsf{ctrl}\gets\mathsf{ctrl}+Jz$, and solve~\eqref{eq:label-eq} over $V$ for base label $D_0\in\{0,1\}^{128}$ and main table $Z_0,\dots,Z_{14}\in\{0,1\}^{32}$.
    \item Output garbled gate $\tilde{G}=(z, Z_0,\dots,Z_{14})$ and output base label $D_0$.
\end{enumerate}
\textbf{$\Eval(\{A_i^{\mathrm{act}}\}_{i=0}^3, \tilde{G}=(z, \{Z_j\}), \mathsf{odd})$:}
\begin{enumerate}\setlength{\itemsep}{1pt}
    \item Read active color $p = (\lsb(A_0^{\mathrm{act}}),\dots,\lsb(A_3^{\mathrm{act}})) \in \Ft^4$. Set $g_0\gets\AND_4$ if public-parity mode and $\mathsf{odd}=1$, else $g_0\gets 0$. Set $\mathsf{ctrl}_{\mathrm{loc}}\gets J_0\gamma(g_0)+Jz$.
    \item For $j\in[15]$: set $X_j^{\mathrm{act}}=\bigoplus_{i\in\supp(\ell_j)} A_i^{\mathrm{act}}$, $b=\ell_j(p)$, $\mathsf{twk}=(\mathsf{gid},2j+b)$, and query $(H_{j,b}, r_{j,b})\gets\mathcal{O}(\mathsf{twk}, X_j^{\mathrm{act}})$ ($15$ queries total).
    \item XOR masks selected by $r_{j,b}$ into $\mathsf{ctrl}_{\mathrm{loc}}$.
    \item For slice $d\in[4]$: XOR active $Z_j$, $H_{j,b}$, and $\mathsf{ctrl}_{\mathrm{loc}}(p)\cdot A_i^{\mathrm{act}}$ bits indicated at index $4p+d$ to form $Y_d\in\{0,1\}^{32}$. Return $Y=(Y_0\|Y_1\|Y_2\|Y_3)=D_0+g(p)\Delta$.
\end{enumerate}
\end{minipage}}
\caption{Gate-level garbling and evaluation procedures.}
\Description{Pseudocode box describing Garble (30 oracle queries) and Eval (15 oracle queries) for a native binary (4,15) linear-slicing gate.}
\label{fig:proto}
\end{figure}

\paragraph{Correctness.}
Evaluating~\eqref{eq:label-eq} at the evaluator's active color $p\in\Ft^4$ cancels every hidden oracle term because $h_{j,b_{\mathrm{hid}}(p,j)}(p)=0$ for all $j\in[15]$. Only the $15$ visible replies $H_{j,\ell_j(p)}$ and the local control mask $\mathsf{ctrl}_{\mathrm{loc}}(p) = R(p)$ remain (hidden control pads in $L_a$ are linear combinations of $h_a$ and likewise vanish at $p$). Moreover, $R = J_0\gamma(g_0) + h + Jz$ satisfies $N(R) = \gamma(g_0) + N(h) + (\gamma(g+g_0) + N(h)) = \gamma(g)$ in $Q^{\oplus 4}$, so the $\Delta$-slice coefficients of $\sum_i R_i(p)A_i(p_i) + g(p)\Delta$ lie in $S=\im(V)$ and are matched by $(D_0, Z_0,\dots,Z_{14})$. Step~4 of $\Eval$ therefore recovers $Y = D_0 + g(p)\Delta$ for every $p\in\Ft^4$ and $g\in\mathcal{F}$.

\begin{theorem}[Circuit-Level Privacy and Obliviousness in the Programmable ROM]
\label{thm:privacy}
Let $(\ell_j,c_j,d_j)_{j=0}^{14}$ satisfy: (i) $\rk(V)=19$, and for every $p\in\Ft^4$ the hidden matrix $[I_4,\{h_a\}_{a\in\mathcal{U}(p)}]$ has rank $19$; (ii) $E_p=D$ for all $p$; (iii) $\dim K=124$ with local projection rank $64$ at all $p$. Then:
(1) \emph{Single-gate uniformity:} for any fixed color $p\in\Ft^4$, truth table $g\in\mathcal{F}$, $\Delta$, active input labels, and $15$ visible oracle replies, $(z,Z_0,\dots,Z_{14})$ is uniform over $\Ft^{\dim D}\times(\{0,1\}^{\lambda/4})^{15}$, independent of $g$ and $\Delta$;
(2) \emph{Full-circuit $\mathsf{prv.sim}$ and $\mathsf{oblv.sim}$ under shared $\Delta$:} for any acyclic circuit $C$ of $|C|$ gates with unique gate IDs $\mathsf{gid}\in[|C|]$, there exist simulators $\Sim_{\mathrm{prv}},\Sim_{\mathrm{oblv}}$ such that any $Q$-query ROM adversary $\mathcal{A}$ has advantage $\mathsf{Adv}^{\mathrm{prv.sim}}_{\mathcal{A}}, \mathsf{Adv}^{\mathrm{oblv.sim}}_{\mathcal{A}} \le \min(1, Q\cdot 2^{1-\lambda})$.
\end{theorem}
\begin{proof}
For~(1), fix $p\in\Ft^4$, $g\in\mathcal{F}$, $\Delta$, and all $15$ visible replies. In~\eqref{eq:z-and-R}, the $15$ hidden control pads are uniform over $\bigoplus_{a\in\mathcal{U}(p)} L_a$; by~(ii), its image under $N$ equals $E_p=D$, so $z$ is uniform over $D$, independent of $g$ and $\Delta$ (condition~(iii) separately ensures full $124$-dimensional homogeneous kernel coverage and unconditioned $64$-dimensional local uniformity of $R(p)$). Conditioning further on all $15$ hidden control pads fixes $z$ and the entire matrix $R$, hence every term in~\eqref{eq:label-eq} except the hidden main hashes. By~(i), the affine map $(H_a)_{a\in\mathcal{U}(p)}\mapsto(Z_0,\dots,Z_{14})$ in~\eqref{eq:label-eq} has an invertible linear part, making $(Z_0,\dots,Z_{14})$ uniform over $(\{0,1\}^{\lambda/4})^{15}$ given $z$ and all control pads.

For~(2), process the $|C|$ gates in topological order $\mathsf{gid}=0,\dots,|C|-1$ under one uniform odd $\Delta\in\{0,1\}^\lambda$ ($2^{\lambda-1}$ choices). All $15|C|$ hidden tweaks $\mathsf{twk}_{\mathrm{hid}}(\mathsf{gid},j)=(\mathsf{gid}\ll 5)\mid(2j+1\oplus\ell_j(p^{(\mathsf{gid})}))$ are pairwise distinct and disjoint from all $15|C|$ visible tweaks. In the ideal experiment, $\Sim_{\mathrm{oblv}}$ (resp.\ $\Sim_{\mathrm{prv}}$) generates $(\tilde{C}, X)$ (and $d$) with lazy random oracle replies and uniform tables, sampling odd $\Delta\xleftarrow{\$}\{0,1\}^\lambda_{\mathrm{odd}}$ only after $\mathcal{A}$ halts. By topological induction and part~(1), the real and ideal distributions are identical unless $\mathcal{A}$ queries some hidden point $(X_j^{\mathrm{act}}\oplus\Delta, \mathsf{twk}_{\mathrm{hid}}(\mathsf{gid},j))$. Because $\Delta$ is independent of $\mathcal{A}$'s $Q$ queries in the ideal transcript and each query matches at most one hidden tweak (pinning down at most one $\Delta$), a union bound yields advantage at most $Q\cdot 2^{1-\lambda}$.
\end{proof}

\subsection{Fixed-Key AES Instantiation and Ideal-Permutation Proof}
\label{sec:tccr}

Following Guo, Katz, Wang, and Yu~\cite{guo2020efficient} and Rosulek and Roy~\cite{rosulek2021three}, we replace the random oracle with a single fixed-key AES-128 permutation $\pi_K:\{0,1\}^{128}\to\{0,1\}^{128}$:
\begin{equation}
\label{eq:tccr}
\TCCR_K^\tau(x, \mathsf{twk}) \;=\; \pi_K\bigl(\sigma_\tau(x) \oplus \mathsf{twk}\bigr) \oplus \sigma_\tau(x),
\end{equation}
where $\mathsf{twk} = (\mathsf{gid} \ll 5) \mid (2j+b) \in \{0,1\}^{128}$ is a unique per-gate, per-slot, per-color tweak, and $\sigma_\tau:\{0,1\}^{128}\to\{0,1\}^{128}$ is the $\mathrm{GF}(2^{32})$-twisted linear orthomorphism on $4\times 32$-bit slices $(x_0,x_1,x_2,x_3)$:
\begin{equation}
\label{eq:sigma-tau}
\sigma_\tau(x_0,x_1,x_2,x_3) \;=\; \bigl(\tau(x_0)\oplus x_2,\;\; \tau(x_1)\oplus x_3,\;\; x_0,\;\; x_1\bigr),
\end{equation}
with $\tau(z) = X\cdot z \bmod (X^{32}+X^7+X^3+X^2+1)$ (\texttt{0x8D}).

\paragraph{Eliminating Slice-Linear Circularity.}
In $4$-slice linear garbling, rewriting~\eqref{eq:label-eq} in active-label coordinates masks each hidden $32$-bit main hash $H_{j,b_{\mathrm{hid}}}$ by a slice-linear circular offset $\Phi_\alpha(\Delta) := \bigoplus_{t=0}^3 \alpha_t \Delta_t$ in $\{0,1\}^{32}$ ($\alpha\in\Ft^4$). Under the standard $64$-bit orthomorphism $(x_L\oplus x_R)\|x_L$, the mask $\alpha=(1,0,1,0)$ cancels $\Delta_0\oplus\Delta_2$ identically in bits $[0{:}32)$, reducing output-collision entropy by $32$ bits ($2^{-96}$). Twisting by $\tau$ fixes this: both $\tau$ and $\tau+I$ have rank $32$ over $\Ft^{32}$, so $\sigma_\tau$ and $\sigma_\tau\oplus I$ are bijections on $\{0,1\}^{128}$, and for all $16$ masks $\alpha\in\Ft^4$ the $44$-bit map $\Delta\mapsto(\Phi_\alpha(\Delta)\|0^{12})\oplus\sigma_\tau(\Delta)_{[0:44)}$ has full rank $44$ on $\Ft^{128}$ (at least $43$ on odd $\Delta$). Combined with $84$ unused upper bits, every output collision has probability at most $2^{-84}\cdot 2^{-43}=2^{1-\lambda}$, while $\tau$ adds only two scalar shifts and XORs per $32$-bit word.

\paragraph{Single AES Call per Slot.}
Across all $30$ pad classes of $\Gpub$ and $\Ghid$, $\max_{a\in[30]}\dim(L_a)=12$ (Table~\ref{tab:slots}), so each reply requires at most $32+12=44 \le 128$ bits. Every slot therefore needs only one fixed-key AES-128 call ($15$ calls in $\Eval$, $30$ in $\Garble$).

\begin{theorem}[Circuit-Level $\mathsf{prv.sim}$ and $\mathsf{oblv.sim}$ in the Ideal-Permutation Model]
\label{thm:tccr-sec}
Let $C$ be an acyclic circuit of $|C|$ gates garbled with $\Gpub$ or $\Ghid$ using $\TCCR_K^\tau$ in~\eqref{eq:tccr}--\eqref{eq:sigma-tau} with unique gate IDs $\mathsf{gid}\in[|C|]$. Modeling $\pi_K$ as an ideal random permutation over $\{0,1\}^\lambda$ ($\lambda=128$), there exist simulators $\Sim_{\mathrm{prv}},\Sim_{\mathrm{oblv}}$ such that any distinguisher $\mathcal{A}$ making at most $Q_{\mathrm{ic}}$ forward/inverse queries to $\pi_K^{\pm 1}$ satisfies
\[
    \mathsf{Adv}^{\mathrm{prv.sim}}_{\mathcal{A}},\;\mathsf{Adv}^{\mathrm{oblv.sim}}_{\mathcal{A}}
    \;\le\; \frac{30|C|\cdot Q_{\mathrm{ic}} + 5(15|C|)^2}{2^{\lambda-1}}.
\]
\end{theorem}
\begin{proof}
We prove the bound directly in the ideal-permutation model, without an auxiliary circular-correlation assumption or exposing $\Delta$.

\emph{Step 1: $\Delta$-free active-coordinate rewrite.}
Fix any gate $\mathsf{gid}\in[|C|]$ with active input color $p^*=p^{(\mathsf{gid})}\in\Ft^4$, active input labels $A_i^{\mathrm{act}}=A_i(p^*_i)$, and color-permuted truth table $g$. Substituting $A_i(p_i) = A_i^{\mathrm{act}} \oplus (p_i \oplus p^*_i)\Delta$ and $D_0 = A_{\mathrm{out}}^{\mathrm{act}} \oplus g(p^*)\Delta$ into~\eqref{eq:label-eq} yields
\begin{equation}
\label{eq:act-rewrite}
\begin{aligned}
A_{\mathrm{out}}^{\mathrm{act}} + \sum_{j=0}^{14} F_j(p) Z_j
&= \sum_{j=0}^{14} h_{j,b_{\mathrm{vis}}}(p) H_{j,b_{\mathrm{vis}}}
 + \sum_{i=0}^{3} R_i(p) A_i^{\mathrm{act}} \\
&\quad + \sum_{j=0}^{14} h_{j,b_{\mathrm{hid}}}(p) H_{j,b_{\mathrm{hid}}}
 + M_\Delta(p)\cdot\Delta,
\end{aligned}
\end{equation}
where $M_\Delta(p) := \sum_{i=0}^3 R_i(p)(p_i\oplus p^*_i) \oplus (g(p)\oplus g(p^*))$. Since $N(R)=\gamma(g)\pmod S$ and constants lie in $S$, each slice of $M_\Delta$ lies in $S$, and $M_\Delta(p^*)=0$. By invariant~(i), $[I_4,\{h_{j,b_{\mathrm{hid}}}\}_{j=0}^{14}]$ is a basis of $S$ in which every $h_{j,b_{\mathrm{hid}}}(p^*)=0$ while $I_4$ spans values at $p^*$. Hence every vector in $S$ vanishing at $p^*$ expands uniquely over $\{h_{j,b_{\mathrm{hid}}}\}$ with zero $I_4$ component: there exist unique bits $\alpha_{j,t}\in\Ft$ determined solely by $(p^*,R,g)$ (independent of $\Delta$) such that
\begin{equation}
\label{eq:m-delta-decomp}
M_\Delta(p)\cdot\Delta \;=\; \sum_{j=0}^{14} h_{j,b_{\mathrm{hid}}}(p)\,\Phi_{\alpha_j}(\Delta),
\quad \Phi_{\alpha_j}(\Delta) := \bigoplus_{t=0}^{3}\alpha_{j,t}\Delta_t.
\end{equation}
The last two sums in~\eqref{eq:act-rewrite} thus merge into $\sum_j h_{j,b_{\mathrm{hid}}}(p)(H_{j,b_{\mathrm{hid}}}\oplus\Phi_{\alpha_j}(\Delta))$. Given only $A_i^{\mathrm{act}}$, the $15$ visible replies, the $15$ hidden $12$-bit pads $r_i$ (which fix $z, R$, and every $\alpha_j$), and the $15$ masked $32$-bit main slices $m_i := H_{j,b_{\mathrm{hid}}}\oplus\Phi_{\alpha_j}(\Delta)$, solving~\eqref{eq:act-rewrite} over $V$ recovers $(Z_0,\dots,Z_{14}, A_{\mathrm{out}}^{\mathrm{act}})$ without knowing $\Delta$.

\emph{Step 2: Two-stage game and H-coefficient bound.}
Let $q_{\mathrm{hid}}=q_{\mathrm{vis}}=15|C|$ and $Q_{\mathrm{tot}}=Q_{\mathrm{ic}}+15|C|$ (counting $\mathcal{A}$'s queries plus the $15|C|$ visible $\pi_K$ calls). In $\mathsf{Real}$, garble $C$ topologically with ideal $\pi_K$ and uniform odd $\Delta$, giving $\mathcal{A}^{\pi_K^{\pm 1}}$ the view $(\tilde{C},X,d)$ (or $(\tilde{C},X)$); each hidden query $i\in[q_{\mathrm{hid}}]$ at $(X_i^{\mathrm{act}},\mathsf{twk}_i)$ yields $r_i=Y_{i,[32:44)}$ and $m_i=Y_{i,[0:32)}\oplus\Phi_{\alpha_i}(\Delta)$, where $Y_i=\TCCR_K^\tau(X_i^{\mathrm{act}}\oplus\Delta,\mathsf{twk}_i)$. In $\mathsf{Ideal}$, answer all $Q_{\mathrm{tot}}$ direct/visible $\pi_K^{\pm 1}$ calls lazily via a partial permutation table $T_\pi$ ($|T_\pi|\le Q_{\mathrm{tot}}$), sample $(r_i,m_i)\xleftarrow{\$}\{0,1\}^{12}\times\{0,1\}^{32}$ independently, and solve~\eqref{eq:act-rewrite} (matching $\Sim_{\mathrm{prv}}$/$\Sim_{\mathrm{oblv}}$ by Theorem~\ref{thm:privacy}(1)). After $\mathcal{A}$ halts, sample uniform odd $\Delta$ and unused upper bits $w_i\xleftarrow{\$}\{0,1\}^{84}$ ($i\in[q_{\mathrm{hid}}]$), and set the retrospective hidden $\pi_K$-pairs
\begin{align*}
    u_i &:= \sigma_\tau(X_i^{\mathrm{act}}\oplus\Delta)\oplus\mathsf{twk}_i,\\
    v_i &:= \bigl((m_i\oplus\Phi_{\alpha_i}(\Delta))\|r_i\|w_i\bigr)\oplus\sigma_\tau(X_i^{\mathrm{act}}\oplus\Delta).
\end{align*}
Call transcript $\tau_{\mathrm{tr}}=(T_\pi,\{(X_i^{\mathrm{act}},\mathsf{twk}_i,r_i,m_i,\alpha_i,w_i)\},\Delta)$ \emph{bad} if:
\begin{itemize}\setlength{\itemsep}{1pt}
    \item $\mathsf{Bad}_1$ ($\exists i, (u,v)\in T_\pi$ with $u_i=u$): since $\sigma_\tau$ is bijective, $\Delta=\sigma_\tau^{-1}(u\oplus\mathsf{twk}_i)\oplus X_i^{\mathrm{act}}$ is uniquely fixed, so $\Pr[\mathsf{Bad}_1]\le q_{\mathrm{hid}}Q_{\mathrm{tot}}/2^{\lambda-1}$.
    \item $\mathsf{Bad}_2$ ($\exists i, (u,v)\in T_\pi$ with $v_i=v$): independent $w_i\in\{0,1\}^{84}$ matches $v_{[44:128)}$ with probability $2^{-84}$. On bits $[0{:}44)$, the linear map $\Delta\mapsto\bigl(\tau(\Delta_0)\oplus\Delta_2\oplus\Phi_{\alpha_i}(\Delta),\; (\tau(\Delta_1)\oplus\Delta_3)_{[0:12)}\bigr)$ has $\rk(\tau)=\rk(\tau+I)=32$ for $X^{32}+X^7+X^3+X^2+1$. For every $\alpha_i\in\Ft^4$, the $\Delta_0$-coefficient $(\tau+\alpha_{i,0}I)$ has rank $\ge 31$ on odd $\Delta$, disjoint from the $12$-bit rank on $(\Delta_1,\Delta_3)$; hence $\Pr[v_i=v]\le 2^{-84}\cdot 2^{-43}=2^{1-\lambda}$ and $\Pr[\mathsf{Bad}_2]\le q_{\mathrm{hid}}Q_{\mathrm{tot}}/2^{\lambda-1}$.
    \item $\mathsf{Bad}_0\cup\mathsf{Bad}_3$ (visible/hidden cross-gate input collisions, i.e., $\exists i\ne j$ in visible $\mathsf{Gb}$ queries ($\mathsf{Bad}_0$) or hidden queries ($\mathsf{Bad}_3$) with $u_i=u_j$, equivalently $\sigma_\tau(X_i^{\mathrm{act}}\oplus X_j^{\mathrm{act}})=\mathsf{twk}_i\oplus\mathsf{twk}_j\ne 0$): to avoid circularity during $\mathsf{Gb}$ (which finishes before $\mathcal{A}$ queries $\pi_K^{\pm 1}$), switch $\pi_K$ on the $q_{\mathrm{vis}}$ visible $\mathsf{Gb}$ queries to a random function $\rho$ ($\mathsf{Ideal}'$), shifting $\Pr[\mathsf{Bad}_0\cup\mathsf{Bad}_3]$ by at most $\binom{q_{\mathrm{vis}}}{2}/2^\lambda$ via the RP--RF switching lemma. In $\mathsf{Ideal}'$, we prove by topological induction over $\mathsf{gid}\in[|C|]$ that every gate output $A_{\mathrm{out}(\mathsf{gid})}^{\mathrm{act}}$ is uniform over $\{0,1\}^\lambda$ conditioned on all earlier wires (even under arbitrary fan-out/reuse):
    (a) if $p^{(\mathsf{gid})}\ne 0$, the map $(Z_0,\dots,Z_{14})\mapsto A_{\mathrm{out}}^{\mathrm{act}}$ in~\eqref{eq:act-rewrite} has full slice rank $4$ for both $\Gpub$ and $\Ghid$, so freshly uniform $Z_j$ yield uniform $A_{\mathrm{out}}^{\mathrm{act}}$;
    (b) if $p^{(\mathsf{gid})}=0$, then $F_j(0)=0$ and~\eqref{eq:act-rewrite} gives $(A_{\mathrm{out}}^{\mathrm{act}})_d = \bigoplus_{j:(c_j)_d=1} H_{j,0}\oplus(R(0)\cdot A_{\mathrm{in}}^{\mathrm{act}})_d$. Crucially, both $\Gpub$ ($J_0=\{0,1,7,8\}$) and $\Ghid$ ($J_0=\{0,3,7,8\}$) have four visible slots whose $c_j$ form the identity basis $I_4$ of $\Ft^4$. Conditioned on $\neg\mathsf{Bad}_0$ prior to gate $\mathsf{gid}$, all four inputs $u_{j,\mathrm{vis}}$ ($j\in J_0$) are fresh in $\rho$, and under a random function their $32$-bit main slices $[0{:}32)$ are independent of the $12$-bit control pads $[32{:}44)$ (which fix $R(0)$); hence the four basis slices sum to a uniform $128$-bit $A_{\mathrm{out}}^{\mathrm{act}}$.
    Now for any pair $(i,j)$ in $\mathsf{Bad}_0$ or $\mathsf{Bad}_3$: if the symbolic XOR $X_i^{\mathrm{act}}\oplus X_j^{\mathrm{act}}$ cancels to $0$, then $\sigma_\tau(0)=0\ne\mathsf{twk}_i\oplus\mathsf{twk}_j$ (probability $0$); otherwise the topologically latest wire $w^*$ in $X_i^{\mathrm{act}}\oplus X_j^{\mathrm{act}}$ contributes $\ge 127$ fresh uniform bits, bounding the collision probability by $2^{1-\lambda}$. Union bounding gives $\Pr_{\mathsf{Ideal}}[\mathsf{Bad}_0\cup\mathsf{Bad}_3]\le \binom{q_{\mathrm{vis}}}{2}/2^\lambda + 2\binom{q_{\mathrm{hid}}}{2}/2^{\lambda-1}$.
    \item $\mathsf{Bad}_4$ ($\exists i\ne j\in[q_{\mathrm{hid}}]$ with $v_i=v_j$): independent uniform $(m_i,r_i,w_i)\in\{0,1\}^{128}$ yield $\Pr[\mathsf{Bad}_4]\le\binom{q_{\mathrm{hid}}}{2}/2^\lambda$.
\end{itemize}
For every good $\tau_{\mathrm{tr}}\notin\mathsf{Bad}$, all $q_{\mathrm{hid}}$ pairs $(u_i,v_i)$ are distinct and disjoint from $T_\pi$, yielding transcript ratio $\prod_{k=0}^{q_{\mathrm{hid}}-1} 2^\lambda/(2^\lambda-|T_\pi|-k)\ge 1$. Patarin's H-coefficient lemma gives
\[
    \mathsf{Adv}_{\mathcal{A}} \le \Pr\Bigl[\textstyle\bigcup_{t=0}^4 \mathsf{Bad}_t\Bigr]
    \le \frac{2q_{\mathrm{hid}}Q_{\mathrm{tot}}+3q_{\mathrm{hid}}^2}{2^{\lambda-1}}
    = \frac{30|C|Q_{\mathrm{ic}}+5(15|C|)^2}{2^{\lambda-1}}. \qedhere
\]
\end{proof}

\subsection{Concrete Security Margin, Composability, and Verification}

\paragraph{Concrete Margin at $\lambda=128$.}
For a million-gate circuit ($|C|=2^{20}$, $15|C|<2^{24}$) and $Q_{\mathrm{ic}}=2^{80}$ ideal-cipher queries, Theorem~\ref{thm:tccr-sec} bounds the advantage by $(2^{105}+5\cdot 2^{48})/2^{127} < 2^{-22}$; even for a billion-gate circuit ($|C|=2^{30}$), the $5(15|C|)^2/2^{127}$ birthday term stays below $2^{-56}$. Multi-instance security~\cite{guo2020better} follows via per-session key diversification.

\paragraph{Tweak Layout and Composability.}
We pack $\mathsf{twk} = (\mathsf{gid} \ll 5) \mid (2j+b) \in \{0,1\}^{128}$, reserving $5$ bits for the $30$ pad classes ($2j+b\in\{0,\dots,29\}$) and $123$ bits for $\mathsf{gid}$ ($2^{123}$ disjoint gate tweaks). Every gate outputs a standard $128$-bit Free-$\XOR$ wire pair $(D_0, D_0\oplus\Delta)$ with color shift $a_{\mathrm{out}}=\lsb(D_0)$, composing directly with Free-$\XOR$, Half Gates, Three Halves, and other $4$-input gates. Both $\Gpub$ and $\Ghid$ drop into malicious protocols that wrap any $\mathsf{prv.sim}$/$\mathsf{oblv.sim}$ Free-$\XOR$ garbling scheme (such as Dual Execution~\cite{huang2012quid} or Cut-and-Choose), whereas Authenticated Garbling~\cite{wang2017authenticated} would additionally require slicing per-wire IT-MACs.

\paragraph{Algebraic Verification.}
Table~\ref{tab:cert} summarizes the verified algebraic invariants of $\Gpub$ and $\Ghid$. Every configuration is self-closed ($D_{\mathrm{init}}=D_{\mathrm{closed}}$), satisfies $E_p=D$ for all $p\in\Ft^4$, attains the full $124$-dimensional homogeneous kernel without right-inverse patching, and passes $1{,}280$ randomized $128$-bit end-to-end evaluations per mode.

\begin{table}[t]
\centering
\caption{Verified algebraic invariants for $\Gpub$ and $\Ghid$. All four configurations satisfy $\rk(V)=19$, $\rk(M_p)=180$, and local projection rank $64/64$ across all $16$ colors without right-inverse patching.}
\label{tab:cert}
\resizebox{\columnwidth}{!}{%
\setlength{\tabcolsep}{3.5pt}
\begin{tabular}{@{}llrrrrrr@{}}
\toprule
Plan & Mode & Main & $D_{\mathrm{init}}$ & $D_{\mathrm{cl}}$ & Total & $\min_p E_p$ & $\dim K$ \\
\midrule
$\Gpub$ & Public parity & 480 & 81 & 81 & \textbf{561} & 81 (unif.) & 124/124 \\
$\Gpub$ & Fully hidden & 480 & 98 & 98 & 578 & 98 (unif.) & 124/124 \\
$\Ghid$ & Public parity & 480 & 86 & 86 & 566 & 86 (unif.) & 124/124 \\
$\Ghid$ & Fully hidden & 480 & 92 & 92 & \textbf{572} & 92 (unif.) & 124/124 \\
\bottomrule
\end{tabular}%
}
\end{table}

\section{Tight Lower Bounds and Phase Transitions}
\label{sec:bounds}

We now prove three unconditional lower bounds for arbitrary acyclic linear-slicing schemes, allowing arbitrary nonlinear slot dependencies $d_j\ne 0$.

\subsection{Public \texorpdfstring{$k$-$\AND$}{k-AND} Bound and \texorpdfstring{$k=4\to 5$}{k=4 to 5} Crossover}

Liu and Wei's lower bound~\cite[Theorem~2]{liu2026linear} assumes that the gate supports all $2^{2^k}$ truth tables. The same bound holds even for a public $k$-$\AND$ gate hiding only the $2^k$ input color shifts:

\begin{theorem}[Tight Acyclic Lower Bound for Public $k$-$\AND$]
\label{thm:kand-lb}
For any $k\ge 2$, any acyclic linear-slicing scheme with $s$ slices and $r$ slots evaluating and hiding the $2^k$ input color shifts of public $k$-$\AND$ $g_0(p)=\prod_{i=0}^{k-1} p_i$ at $p=0$ satisfies $r/s \ge (2^k-1)/k$.
\end{theorem}
\begin{proof}
In $(\Ft^s)^{2^k}$,~\eqref{eq:slot-rec} gives $h_{j,0}=c_j+F_j+\sum_{u<j} d_{j,u} F_u$, so multiplying by $X_i$ yields $X_i h_{j,0} = X_i c_j + X_i F_j + \sum_{u<j} d_{j,u}(X_i F_u)$. Hence $\im(N^{(1)}) = \spn\{X_i I_s\} + M_0^{(1)} \pmod S$, where $M_0^{(1)}=\spn\{X_i F_j\}\bmod S$ is the hidden control image at $p=0$. Let $\pi_k:(\Ft^s)^{2^k}\to\Ft^s$ be the degree-$k$ ANF projection and $d_k=\dim\pi_k(S)\le s$. Since $\deg(X_i I_s)=1<k$, $\pi_k(\im(N^{(1)})+S)=\pi_k(M_0^{(1)}+S)$; solvability of $g_0 I_s$ forces $\dim\pi_k(M_0^{(1)}\bmod S)=s-d_k$. Meanwhile, the $2^k$ shifts $g_0(p+a)+g_0(p)$ span all non-constant functions $T_1$ of degree $\le k-1$ ($\dim T_1=(2^k-2)s$), and privacy at $p=0$ requires $T_1\bmod S\subseteq M_0^{(1)}\bmod S$. Since $r-d_k$ basis vectors of $S$ lie in $\ker\pi_k$, $\dim((T_1+S)/S)=(2^k-2)s-(r-d_k)$, disjoint from the $s-d_k$ degree-$k$ quotient directions. Thus
\begin{align*}
    (k-1)r \ge \dim M_0^{(1)}
    &\ge \bigl((2^k-2)s - r + d_k\bigr) + (s - d_k) \\
    &= (2^k-1)s - r,
\end{align*}
giving $kr \ge (2^k-1)s$.
\end{proof}

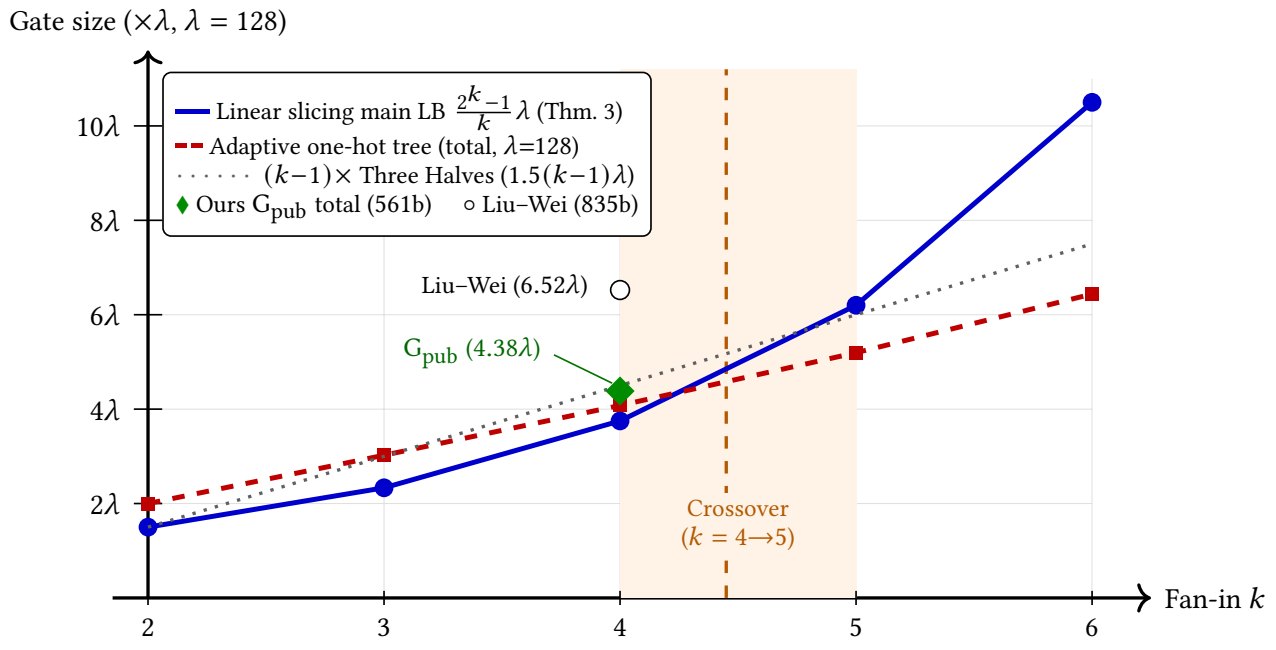
\begin{figure}[t]
\centering
\resizebox{\columnwidth}{!}{%
\begin{tikzpicture}[xscale=2.0, yscale=0.40]
  \draw[gray!25, very thin] (2,0) grid[xstep=1, ystep=2] (6,11);
  \draw[->, thick] (1.85,0) -- (6.25,0) node[right, font=\footnotesize] {Fan-in $k$};
  \draw[->, thick] (2,0) -- (2,11.6) node[above, font=\footnotesize] {Gate size ($\times\lambda$, $\lambda=128$)};
  \fill[orange!10] (4.0,0) rectangle (5.0,11.2);
  \draw[orange!70!black, dashed, thick] (4.45,0) -- (4.45,11.2);
  \node[font=\scriptsize, orange!70!black, align=center, fill=orange!10, inner sep=1.5pt] at (4.50, 1.55) {Crossover\\($k=4{\to}5$)};
  \foreach \x in {2,3,4,5,6}
    \draw (\x,0.15) -- (\x,-0.15) node[below, font=\footnotesize] {\x};
  \foreach \y in {2,4,6,8,10}
    \draw (2.06,\y) -- (1.94,\y) node[left, font=\footnotesize] {$\y\lambda$};
  \draw[blue!80!black, very thick] (2,1.50) -- (3,2.333) -- (4,3.75) -- (5,6.20) -- (6,10.50);
  \foreach \x/\y in {2/1.50, 3/2.333, 4/3.75, 5/6.20, 6/10.50}
    \node[circle, fill=blue!80!black, inner sep=1.6pt] at (\x,\y) {};
  \draw[red!75!black, very thick, dashed] (2,2.00) -- (3,3.023) -- (4,4.078) -- (5,5.195) -- (6,6.438);
  \foreach \x/\y in {2/2.00, 3/3.023, 4/4.078, 5/5.195, 6/6.438}
    \node[rectangle, fill=red!75!black, inner sep=1.6pt] at (\x,\y) {};
  \draw[gray!75!black, thick, dotted] (2,1.50) -- (3,3.00) -- (4,4.50) -- (5,6.00) -- (6,7.50);
  \node[diamond, fill=green!55!black, inner sep=1.8pt] (gpub) at (4,4.383) {};
  \draw[green!45!black, thin] (gpub.north west) -- (3.72,5.15);
  \node[font=\scriptsize, green!40!black, anchor=east] at (3.72,5.20) {$\Gpub$ ($4.38\lambda$)};
  \node[circle, draw=black, fill=white, inner sep=1.6pt] (lw) at (4,6.523) {};
  \node[font=\scriptsize, anchor=east] at (3.92,6.60) {Liu--Wei ($6.52\lambda$)};
  \node[draw, fill=white, rounded corners=2pt, font=\scriptsize, anchor=north west, align=left] at (2.06,11.15) {
    \textcolor{blue!80!black}{\rule[0.5ex]{1.4em}{1.2pt}} Linear slicing main LB $\frac{2^k-1}{k}\lambda$ (Thm.~\ref{thm:kand-lb})\\
    \textcolor{red!75!black}{\rule[0.5ex]{0.45em}{1.2pt}\hspace{0.2em}\rule[0.5ex]{0.45em}{1.2pt}} Adaptive one-hot tree (total, $\lambda{=}128$)\\
    \textcolor{gray!75!black}{$\cdots\cdots$} $(k{-}1)\times$ Three Halves ($1.5(k{-}1)\lambda$)\\
    \textcolor{green!55!black}{$\blacklozenge$} Ours $\Gpub$ total ($561$b) \quad $\circ$ Liu--Wei ($835$b)
  };
\end{tikzpicture}%
}
\caption{Fan-in crossover for public $k$-$\AND$ at $\lambda=128$. Non-adaptive linear slicing has a smaller main table for $k\in\{2,3,4\}$ and loses exponentially for $k\ge 5$. At $k=4$, $\Gpub$ ($4.38\lambda$) improves on both Liu--Wei ($6.52\lambda$) and $3\times$ Three Halves ($4.50\lambda$).}
\Description{Line chart comparing gate size in multiples of lambda for fan-in k from 2 to 6, showing linear slicing lower bound crossing adaptive one-hot garbling between k=4 and k=5, with G_pub at 4.38 lambda and Liu-Wei at 6.52 lambda.}
\label{fig:phase}
\end{figure}

\begin{corollary}[Fan-In Crossover at $k=4\to 5$]
\label{cor:phase}
Comparing non-adaptive linear slicing ($\ge\frac{2^k-1}{k}\lambda$) against adaptive one-hot tree garbling~\cite{heath2021onehot,heath2025tensor} for public $k$-$\AND$ ($k(\lambda-1)+2^k-2$ bits; Fig.~\ref{fig:phase} and Table~\ref{tab:phase}), linear slicing has a smaller main table for $k\in\{2,3,4\}$ ($1.5\lambda<2\lambda$, $2.333\lambda<3\lambda$, $3.75\lambda<4\lambda$) and grows exponentially worse for $k\ge 5$ ($6.20\lambda > 5.20\lambda$ at $k=5$; $10.50\lambda > 6.44\lambda$ at $k=6$). Thus $k=4$ is the largest fan-in at which linear slicing remains competitive in main-table size.
\end{corollary}

\paragraph{Comparison with Adaptive One-Hot Garbling.}
Building on Heath--Kolesnikov one-hot garbling~\cite{heath2021onehot} (the single-correction-per-level tree of~\cite{heath2025tensor} with $\F_{2^{127}}$-compressed output selection, related to~\cite{heath2024logrow}), an adaptive one-hot tree for public $k$-$\AND$ sends one $(\lambda-1)$-bit string per level plus $2^k-2$ pointer bits, totaling $k(\lambda-1)+2^k-2$ bits ($522$b at $k=4$, $665$b at $k=5$). Although its $O(k\lambda)$ scaling dominates $\frac{2^k-1}{k}\lambda$ for $k\ge 5$, evaluation is sequential across levels ($29$ dependent hashes at $k=4$ plus $\F_{2^{127}}$ arithmetic) and cannot hide arbitrary $4$-LUTs without $O(2^k\lambda)$ overhead; $\Gpub$ and $\Ghid$ are non-adaptive ($15$ parallel AES calls), $\XOR$-only, and hide all $2^{16}$ $4$-LUTs in $572$ bits.

\begin{table}[t]
\centering
\caption{Fan-in crossover for public $k$-$\AND$ ($\lambda=128$): linear-slicing main lower bound (Theorem~\ref{thm:kand-lb}) vs.\ adaptive one-hot tree~\cite{heath2021onehot,heath2025tensor}.}
\label{tab:phase}
\resizebox{\columnwidth}{!}{%
\setlength{\tabcolsep}{3.5pt}
\begin{tabular}{@{}crrrrl@{}}
\toprule
$k$ & Slicing LB & Main & Best Total & One-Hot & Main Winner \\
\midrule
2 & $1.500\lambda$ & 192 & 192/197 & 256 & Linear slicing \\
3 & $2.333\lambda$ & 299$^\dagger$ & 326 & 387 & Linear slicing \\
\textbf{4} & $\mathbf{3.750\lambda}$ & \textbf{480} & \textbf{561 (ours)} & \textbf{522} & \textbf{Slicing (boundary)} \\
\midrule
5 & $6.200\lambda$ & 794 & --- & 665 & Adaptive one-hot \\
6 & $10.500\lambda$ & 1,344 & --- & 824 & Adaptive one-hot \\
7 & $18.143\lambda$ & 2,323 & --- & 1,015 & Adaptive one-hot \\
8 & $31.875\lambda$ & 4,080 & --- & 1,270 & Adaptive one-hot \\
\bottomrule
\multicolumn{6}{@{}l@{}}{\scriptsize $^\dagger$ $7\lceil 128/3\rceil=301$b due to ceiling; $k=4$ divides $128$ cleanly ($15\cdot 32=480$b).}
\end{tabular}%
}
\end{table}

\subsection{Multi-Output Pointwise and 2-Plane Submodularity Lower Bounds}

For a public function $F:\Ft^k\to\Ft^m$, define $D_a(q)=F(q+a)+F(q)+F(a)+F(0)$, the differential subspace $D_q:=\spn\{D_a(q):a\in\Ft^k\}\subseteq\Ft^m$, and the pointwise differential rank $\rho_q:=\dim_2 D_q$.

\begin{theorem}[Multi-Output Pointwise Lower Bound]
\label{thm:multi-lb}
Any acyclic linear-slicing scheme $(s,r)$ for $F:\Ft^k\to\Ft^m$ with identical zero-point visible control distributions across all input shifts $a\in\Ft^k$ satisfies, for every $q\in\Ft^k\setminus\{0\}$,
\[
    U_q := D_q \otimes \Ft^s \;\subseteq\; S_q := \spn\{F_j(q) : j\in[r]\},\quad
    \frac{r}{s} \;\ge\; \frac{1}{2^{k-1}} \sum_{q\ne 0} \rho_q.
\]
\end{theorem}
\begin{proof}
By zero-point privacy, for any $a\in\Ft^k$ there exist solutions $R^{(a)}, R^{(0)}\in S^{ks}$ agreeing at $p=0$. Their difference $\Delta R_{i,t}\in S$ vanishes at $p=0$, hence lies in $\spn\{F_0,\dots,F_{r-1}\}$. Subtracting~\eqref{eq:ctrl-eq} for $F(\cdot+a)$ and $F(\cdot)$ and eliminating constants via $p=0$ gives
\[
    D_a(q)\otimes e_t = \sum_{i=0}^{k-1} q_i \Delta R_{i,t}(q) + \sum_{j=0}^{r-1} \beta_{j,t} F_j(q) \in S_q,
\]
so $U_q\subseteq S_q$. Since $F_j(q)=0$ whenever $\ell_j(q)=0$, we have $\#\{j:\ell_j(q)=1\}\ge \dim S_q \ge s\rho_q$; summing over all $q\ne 0$ yields $2^{k-1}r \ge s\sum_{q\ne 0}\rho_q$.
\end{proof}

Arbitrary nonlinear dependencies $d_j\ne 0$ do not alter the pointwise subspaces $S_q$:

\begin{lemma}[Acyclic Span Invariance]
\label{lem:span-inv}
For any acyclic specification $(\ell_j,c_j,d_j)_{j=0}^{r-1}$ (arbitrary $d_j\in\Ft^j$) and every $q\in\Ft^k\setminus\{0\}$, setting $V_\ell:=\spn\{c_j:\ell_j=\ell\}\subseteq\Ft^{ms}$,
\[
    S_q := \spn\{F_j(q) : j\in[r]\} \;=\; \spn\{c_j : \ell_j(q)=1\} \;=\; \sum_{\ell:\ell(q)=1} V_\ell.
\]
\end{lemma}
\begin{proof}
By strong induction on $j$: $F_0(q)=\ell_0(q)c_0$. For general $j$, $F_j(q)=\ell_j(q)\bigl(c_j+\sum_{u<j} d_{j,u}F_u(q)\bigr)$. If $\ell_j(q)=0$, $F_j(q)=0$; if $\ell_j(q)=1$, then $F_j(q)+c_j$ already lies in $\spn\{F_u(q):u<j\}$, which equals $\spn\{c_u:u<j,\,\ell_u(q)=1\}$ by induction, so adjoining $F_j(q)$ yields the same subspace as adjoining $c_j$.
\end{proof}

\begin{theorem}[2-Plane Submodularity Bound]
\label{thm:2plane}
Under Theorem~\ref{thm:multi-lb} (with arbitrary acyclic $d_j\in\Ft^j$), for every $2$-plane $P=\{0,q_1,q_2,q_3\}\subset\Ft^k$ ($q_3=q_1+q_2$),
\begin{equation}
\label{eq:2plane}
\begin{aligned}
    \dim S_{q_1}+\dim S_{q_2}+\dim S_{q_3} &\;\ge\; s\cdot\beta(P),\\
    \beta(P) := \dim\Bigl(\bigcap_{a=1}^3 D_{q_a}\Bigr)
    &+ \frac{2}{3}\sum_{1\le a<b\le 3}\dim(D_{q_a}+D_{q_b}).
\end{aligned}
\end{equation}
Hence for any weights $w_P\ge 0$ with $\sum_{P\ni q} w_P\le 1$ and $z_q:=1-\sum_{P\ni q} w_P$,
\begin{equation}
\label{eq:2plane-dual}
    \frac{r}{s} \;\ge\; \frac{1}{2^{k-1}}\left(\sum_P w_P \beta(P) + \sum_{q\ne 0} z_q \rho_q\right).
\end{equation}
\end{theorem}
\begin{proof}
Partition $H_{q_1}\cup H_{q_2}\cup H_{q_3}$ into $A=H_{q_1}\cap H_{q_2}$, $B=H_{q_1}\cap H_{q_3}$, and $C=H_{q_2}\cap H_{q_3}$. By Lemma~\ref{lem:span-inv}, $S_{q_1}=V_A+V_B$, $S_{q_2}=V_A+V_C$, and $S_{q_3}=V_B+V_C$. Set $L:=U_{q_1}\cap U_{q_2}\cap U_{q_3}$. By submodularity of subspace dimension:
\begin{align*}
    \dim S_{q_1}+\dim S_{q_2} &\ge \dim(V_A+U_{q_1})+\dim(V_A+U_{q_2}) \\
    &\ge \dim(V_A+L)+\dim(U_{q_1}+U_{q_2}),
\end{align*}
and cyclically for $(B;q_1,q_3)$ and $(C;q_2,q_3)$. Second, since $L\subseteq U_{q_1}\subseteq S_{q_1}=V_A+V_B$,
\[
    \dim(V_A+L)+\dim(V_B+L) \ge \dim L + \dim S_{q_1},
\]
and cyclically for $q_2,q_3$. Adding twice the sum of the first three inequalities to the sum of the second three cancels $\dim(V_A+L)+\dim(V_B+L)+\dim(V_C+L)$ identically and gives~\eqref{eq:2plane}. Double counting $2^{k-1}r \ge \sum_{q\ne 0}\sum_{\ell\in H_q}\dim V_\ell \ge \sum_{q\ne 0}\dim S_q$ yields~\eqref{eq:2plane-dual}.
\end{proof}

\paragraph{Worked Example: Triangle $K_3=(xy,yz,zx)$.}
For $K_3$ ($k=3,m=3$), the $7$ differential subspaces $D_q$ ($q\in\Ft^3\setminus\{0\}$) are the $7$ distinct $2$-dimensional hyperplanes of $\Ft^3$ ($\rho_q=2$, giving $14/4=3.5$ under Theorem~\ref{thm:multi-lb}). For any $2$-plane $P=\{0,q_1,q_2,q_3\}\subset\Ft^3$, the three distinct hyperplanes $D_{q_1},D_{q_2},D_{q_3}$ satisfy $D_{q_a}+D_{q_b}=\Ft^3$ (dimension $3$) and $\bigcap_{a=1}^3 D_{q_a}=\langle q_1,q_2\rangle^\perp$ (dimension $1$). Hence $\beta(P) = 1 + \frac{2}{3}(3+3+3) = 7$, improving on $2+2+2=6$ by $1$. Assigning uniform weight $w_P=1/3$ to all $7$ $2$-planes (each $q\ne 0$ lies in $3$ planes) gives
\[
    \frac{r}{s} \;\ge\; \frac{1}{4}\sum_{P}\frac{1}{3}\cdot 7 \;=\; \frac{49}{12} \approx 4.0833,
\]
forcing $r\ge 5$ at $s=1$ and $r\ge \lceil 49/6\rceil = 9 = 4.5s$ at $s=2$.

\begin{corollary}[$s=2$ Optimality on Cycles and Keccak $\chi$]
\label{cor:chi}
Exact rational dual certificates (Appendix~\ref{app:certs}) establish the following unconditional bounds for all acyclic schemes:
$K_3$: $r/s\ge 49/12\approx 4.083$ ($s=2\Rightarrow r\ge 9=4.5s$);
$C_4$: $r/s\ge 89/16=5.563$ ($s=2\Rightarrow r\ge 12=6.0s$);
Keccak $\chi$ ($C_5$, SHA-3): $6$ dihedral $D_5$-orbits with weights $(22,1,6,8,14,4)/30$ give $r/s\ge 85/12\approx 7.083$ ($s=2\Rightarrow r\ge 15=7.5s$, also ruling out $(3,20\text{--}21)$ and $(4,25\text{--}28)$);
$C_6$: $r/s\ge 821/96\approx 8.552$ ($s=2\Rightarrow r\ge 18=9.0s$).
\end{corollary}

\paragraph{Cycles, Complete Graphs, and Relaxation Tightness.}
The same $2$-plane duals raise the bounds across all cyclic and dense quadratic maps in Table~\ref{tab:multi-lb} (e.g., $+0.58\lambda$ to $+1.08\lambda$ on $K_3, C_4, C_5, C_6$, where every cycle exceeds $(1.5n-0.5)\lambda$, making $r\ge 3n=1.5ns$ tight at $s=2$; $+1.25\lambda$ and $+1.94\lambda$ on $K_4, K_5$; and $6.50\lambda\to 6.75\lambda$ on PRESENT/GIFT S-boxes). Adjacent terms $x_ix_{i+1}$ and $x_{i+1}x_{i+2}$ induce distinct hyperplanes $D_{q_a}$ whose pairwise sums span $\Ft^m$ while retaining a nontrivial triple intersection (e.g., $\beta(P)=12$ vs.\ $\sum\rho_q=11$ on Keccak $\chi$ orbit~$4$). To test whether higher-order information inequalities tighten $49/12$ ($K_3$) or $85/12$ (Keccak $\chi$), we solved the $\mathrm{GL}_3(\Ft)$-symmetric $14$-subspace Shannon LP on $K_3$ (including all Ingleton inequalities) and lattice-closed $3$-plane Shannon LPs on $C_4$ and Keccak $\chi$; all match Theorem~\ref{thm:2plane}. Thus Theorem~\ref{thm:2plane} saturates pure subspace-covering relaxations; closing the $s\ge 3$ gap ($7.083\lambda$ vs.\ $7.5\lambda$) requires using $N(R)=\gamma(g)$ directly. Corollary~\ref{cor:chi} explains why multi-core C searches on Keccak $\chi$ at $(2,14)$, $(2,13)$, $(3,20)$, and $(4,25)$ stalled; targeted searches at $(3,13)$ ($K_3$) and $(3,22)$ ($\chi$) likewise found no full-rank solution.

\begin{table*}[t]
\centering
\caption{Unconditional acyclic linear-slicing lower bounds: pointwise Theorem~\ref{thm:multi-lb} vs.\ $2$-plane submodularity Theorem~\ref{thm:2plane} (exact rational dual certificates), compared with the $1.5\lambda$-per-$\AND$ Three Halves baseline.}
\label{tab:multi-lb}
\small
\setlength{\tabcolsep}{5.5pt}
\begin{tabular}{@{}lccccrrl@{}}
\toprule
Target Function $F$ & $(k,m)$ & $\AND$s & $3/2$-Base & Thm.~\ref{thm:multi-lb} & Thm.~\ref{thm:2plane} & $s{=}2$ LB & Status \\
\midrule
$\AND$-chain $(xy, xyz)$ & $(3,2)$ & 2 & $3.00\lambda$ & $\mathbf{3.250\lambda}$ & $3.250\lambda$ & $r\ge 7$ & Ruled out ($>3.0\lambda$) \\
$2$-bit adder $(c_1, c_2)$ & $(4,2)$ & 2 & $3.00\lambda$ & $\mathbf{3.375\lambda}$ & $3.375\lambda$ & $r\ge 7$ & Ruled out ($>3.0\lambda$) \\
$4$-in $3$-out $\AND$-chain & $(4,3)$ & 3 & $4.50\lambda$ & $\mathbf{5.125\lambda}$ & $5.125\lambda$ & $r\ge 11$ & Ruled out ($>4.5\lambda$) \\
PRESENT~\cite{bogdanov2007present} / GIFT~\cite{banik2017gift} S-box & $(4,4)$ & 4 & $6.00\lambda$ & $6.500\lambda$ & $\mathbf{6.750\lambda}$ & $r\ge 14$ & Ruled out ($>6.0\lambda$) \\
\midrule
Triangle $K_3$ & $(3,3)$ & 3 & $4.50\lambda$ & $3.500\lambda$ & $\mathbf{4.083\lambda}$ & $\mathbf{r\ge 9}$ & Tight at $s=2$ ($4.5\lambda$) \\
$4$-Cycle $C_4$ & $(4,4)$ & 4 & $6.00\lambda$ & $4.875\lambda$ & $\mathbf{5.563\lambda}$ & $\mathbf{r\ge 12}$ & Tight at $s=2$ ($6.0\lambda$) \\
Keccak $\chi$ ($C_5$)~\cite{bertoni2013keccak} & $(5,5)$ & 5 & $7.50\lambda$ & $6.188\lambda$ & $\mathbf{7.083\lambda}$ & $\mathbf{r\ge 15}$ & Tight at $s=2$ ($7.5\lambda$) \\
$6$-Cycle $C_6$ & $(6,6)$ & 6 & $9.00\lambda$ & $7.469\lambda$ & $\mathbf{8.552\lambda}$ & $\mathbf{r\ge 18}$ & Tight at $s=2$ ($9.0\lambda$) \\
Complete $K_4$ / $K_5$ & $(4,6)/(5,10)$ & 6/10 & $9/15\lambda$ & $5.63/7.75\lambda$ & $\mathbf{6.88/9.69\lambda}$ & $14/20$ & $+1.25 / +1.94\lambda$ gain \\
\bottomrule
\end{tabular}
\end{table*}

\section{Hardware-AES Implementation and Evaluation}
\label{sec:bench}

\subsection{L1-Resident C11 Engine}

A natural implementation concern for multi-input linear slicing is the cost of solving the $180$-bit control system~\eqref{eq:ctrl-eq} and the $19$-column basis system~\eqref{eq:label-eq} at runtime. Because $(V, D, \{L_a\}, J_0, J)$ are fixed public constants shared across all gates, we remove all runtime Gaussian elimination and data-dependent bit-scanning branches via three precomputation techniques in our open-source C11 engine~\cite{lu2026garbledcircuit} (supporting both ARMv8-AES NEON and x86-64 AES-NI):
\begin{enumerate}
    \item \emph{Absorbing $\ker(N)$ into the garbling pads:} Substituting $z = D^{-1}(\gamma(g+g_0)) + \sum_{a=0}^{29} D^{-1}(N(h_a))$ into~\eqref{eq:z-and-R} gives
    \[
        R \;=\; \bigl(J_0\gamma(g_0)+J\gamma(g+g_0)\bigr) + \sum_{a=0}^{29}\bigl(h_a + JN(h_a)\bigr),
    \]
    which removes the $21\text{--}23$ $z\mapsto Jz$ table lookups from $\Garble$. Since each $q_a:=h_a+JN(h_a)$ lies in $\ker N$ and each truth-table basis bit $e_p$ maps linearly (including in public-parity mode), all $20$ columns ($16$ input slices and $4$ $\Delta$-slices) lie in $\im(V)$ and can be composed with $V^{-1}$ offline, removing runtime left-inverse tables as well.
    \item \emph{Transposed $64$-byte cache-line LUTs ($86.1$\,KB):} Transposing the $20\times 19$-bit $V$-coordinate matrix into $19$ rows of $20$ bits ($48$ bytes) and packing $(z_0, z_1\!\parallel\! r_{18}, r_{0..17})$ places each $4$-bit nibble entry in a single $64$-byte cache line accumulated across $4$ NEON registers ($4$ \texttt{veorq} instructions per nibble). Omitting unused third nibbles for pad classes with $\dim L_a\le 8$ keeps the full $\Garble$ table at $86.1$\,KB, fitting inside Apple Silicon's $128$\,KB L1d cache.
    \item \emph{Branchless nibble projection and batched AES:} Precomputing $16$-entry $32$-bit XOR tables per wire ($11$ straight-line XORs per wire) replaces bit-scan loops in both $\Garble$ and $\Eval$ with branchless $4$-bit lookups. Batching the final $2$ (resp.\ $3$) AES calls $2$- or $4$-way hides AES pipeline latency.
\end{enumerate}
Table~\ref{tab:mem} lists the resulting read-only memory footprint ($210.6$\,KB total for $\Gpub$, $214.6$\,KB for $\Ghid$, with roughly $7.9$\,KB accessed per active color in $\Eval$). Before timing, the harness self-tests $\Gpub$ ($1{,}280$ evaluations), $\Ghid$ ($1{,}280$ evaluations), the $21$-gate $64$-$\AND$ tree ($81$ inputs), and Half Gates with zero errors.

\begin{table}[t]
\centering
\caption{Read-only L1/L2 lookup table footprint (KB) in our C11 engine (no runtime Gaussian elimination).}
\label{tab:mem}
\resizebox{\columnwidth}{!}{%
\setlength{\tabcolsep}{4pt}
\begin{tabular}{@{}llrrr@{}}
\toprule
Path & Table Component & $\Gpub$ & $\Ghid$ & Per-Gate Access \\
\midrule
\multirow{3}{*}{$\Eval$}
  & Visible pad nibble LUT & 82.0\,KB & 82.0\,KB & 41 lookups (5.1\,KB slice) \\
  & Control $Jz$ nibble LUT & 42.0\,KB & 46.0\,KB & 21--23 lookups (2.8\,KB slice) \\
  & Slot/base masks & 0.5\,KB & 0.5\,KB & 15 AES-E + 4-grp nib XOR \\
\midrule
\multirow{3}{*}{$\Garble$}
  & $\ker(N)$ pad $64$B LUT & 82.0\,KB & 82.0\,KB & 82 NEON 64B lookups \\
  & Target truth-table $64$B LUT & 4.0\,KB & 4.0\,KB & 4 NEON 64B lookups \\
  & Slot $H$-to-$V$ masks & 0.1\,KB & 0.1\,KB & 30 AES-E + 5-grp nib XOR \\
\midrule
\textbf{Total} & Shared read-only footprint & \textbf{210.6\,KB} & \textbf{214.6\,KB} & Fits L1d/L2, branchless \\
\bottomrule
\end{tabular}%
}
\end{table}

\begin{table*}[t]
\centering
\caption{Single-thread C11 hardware-AES ($\TCCR_K^\tau$) microbenchmark on Apple M5 Pro (\texttt{ARMv8-AES NEON}, $N=200{,}000$ chained gates). LAN/WAN columns report measured $(\text{Garble}+\text{Eval})$ CPU time plus analytical serialization ($\text{bits}/\text{BW}$).}
\label{tab:bench-hw}
\small
\setlength{\tabcolsep}{5.5pt}
\begin{tabular}{@{}lrrrrrrr@{}}
\toprule
Scheme (full C11 implementations) & Bits & AES-E & Garble (ns) & Eval (ns) & LAN 1\,Gbps & WAN 50\,Mbps & WAN 10\,Mbps \\
\midrule
$3\times$ Half Gates~\cite{zahur2015two} (public $4$-$\AND$) & 768 & 6 & 27.9 & 20.9 & 816.8\,ns & 15.41\,$\mu$s & 76.85\,$\mu$s \\
$3\times$ Three Halves (\S6.1, 195b)~\cite{rosulek2021three} & 585 & 9 & 55.2 & 45.6 & 685.8\,ns & 11.80\,$\mu$s & 58.60\,$\mu$s \\
Sequential $2$-$\AND$(195)${\to}3$-LUT ($129$b wires, Thm.~\ref{thm:affine-nf}) & 521 & 10 & 83.7 & 41.7 & 646.4\,ns & 10.55\,$\mu$s & 52.23\,$\mu$s \\
\textbf{Ours $\Gpub$ (1-layer native $128$b, public parity)} & \textbf{561} & \textbf{15} & \textbf{129.3} & \textbf{52.3} & \textbf{742.6\,ns} & \textbf{11.40\,$\mu$s} & \textbf{56.28\,$\mu$s} \\
\midrule
$7\times$ Three Halves (hidden $4$-LUT)$^\ddagger$ & 1,386 & 21 & 141.6 & 90.5 & 1,618.1\,ns & 27.95\,$\mu$s & 138.83\,$\mu$s \\
Hybrid $2{\times}(3,7){+}1{\times}$3H (hidden, $129$b wires)$^\ddagger$ & 866 & 17 & 134.2 & 71.7 & 1,071.9\,ns & 17.53\,$\mu$s & 86.81\,$\mu$s \\
Liu--Wei Table~2 $(8,30)$ [30 AES$^\dagger$] & 840 & 30 & 1,307.4 & 174.0 & 2,321.4\,ns & 18.28\,$\mu$s & 85.48\,$\mu$s \\
Liu--Wei Table~2 $(8,30)$ [15 AES, packed$^\dagger$] & 840 & 15 & 1,247.5 & 150.4 & 2,237.9\,ns & 18.20\,$\mu$s & 85.40\,$\mu$s \\
\textbf{Ours $\Ghid$ (1-layer native $128$b, hidden $4$-LUT)} & \textbf{572} & \textbf{15} & \textbf{108.6} & \textbf{46.7} & \textbf{727.4\,ns} & \textbf{11.60\,$\mu$s} & \textbf{57.36\,$\mu$s} \\
\bottomrule
\multicolumn{8}{@{}l@{}}{\scriptsize $^\dagger$ Table~2~\cite{liu2026linear} $\Fq$ $(4,15){\to}\Ft$ $(8,30)$ with $360$b control ($840$b implemented;~\cite{liu2026linear} reports $835$b). $^\ddagger$ Uniform $198$b linear 3H ($1{,}383$/$865$b with 5b MUX).}
\end{tabular}
\end{table*}

\subsection{Single-Thread, Multi-Thread, and Platform Portability}

\begin{figure}[t]
\centering
\resizebox{\columnwidth}{!}{%
\begin{tikzpicture}[xscale=0.72, yscale=0.028]
  \draw[gray!25, very thin] (1,0) grid[xstep=1, ystep=30] (8.2,126);
  \draw[->, thick] (0.8,0) -- (8.6,0) node[right, font=\scriptsize] {Threads};
  \draw[->, thick] (1,0) -- (1,134) node[above, font=\scriptsize] {Throughput (M gates/s)};
  \foreach \x in {1,2,4,8}
    \draw (\x,2.2) -- (\x,-2.2) node[below, font=\scriptsize] {\x};
  \foreach \y in {0,30,60,90,120}
    \draw (1.12,\y) -- (0.88,\y) node[left, font=\scriptsize] {\y};

  \draw[blue!80!black, very thick] (1,20.58) -- (2,40.64) -- (4,79.77) -- (8,122.61);
  \foreach \x/\y in {1/20.58, 2/40.64, 4/79.77, 8/122.61}
    \node[circle, fill=blue!80!black, inner sep=1.5pt] at (\x,\y) {};
  \node[font=\tiny, blue!80!black, anchor=east] at (7.80, 126.5) {$\Gpub$ Eval (122.6M/s)};

  \draw[cyan!70!black, thick] (1,20.10) -- (2,40.37) -- (4,78.60) -- (8,120.41);
  \foreach \x/\y in {1/20.10, 2/40.37, 4/78.60, 8/120.41}
    \node[circle, draw=cyan!70!black, fill=white, inner sep=1.3pt] at (\x,\y) {};
  \node[font=\tiny, cyan!60!black, fill=white, inner sep=0.6pt, anchor=east] at (7.80, 111.5) {$\Ghid$ Eval (120.4M/s)};

  \draw[orange!80!black, thick, dashed] (1,13.13) -- (2,26.55) -- (4,49.76) -- (8,83.41);
  \foreach \x/\y in {1/13.13, 2/26.55, 4/49.76, 8/83.41}
    \node[diamond, fill=orange!80!black, inner sep=1.3pt] at (\x,\y) {};
  \node[font=\tiny, orange!75!black, fill=white, inner sep=0.6pt, anchor=east] at (7.80, 88.0) {$2{\times}(3,7){+}3$H Eval (83.4M/s)};

  \draw[red!70!black, thick, dotted] (1,11.01) -- (2,21.12) -- (4,41.43) -- (8,77.19);
  \foreach \x/\y in {1/11.01, 2/21.12, 4/41.43, 8/77.19}
    \node[rectangle, fill=red!70!black, inner sep=1.3pt] at (\x,\y) {};
  \node[font=\tiny, red!70!black, fill=white, inner sep=0.6pt, anchor=east] at (7.80, 72.5) {$7\times$3H Eval (77.2M/s)};

  \draw[teal!75!black, very thick] (1,9.59) -- (2,18.86) -- (4,36.90) -- (8,58.26);
  \foreach \x/\y in {1/9.59, 2/18.86, 4/36.90, 8/58.26}
    \node[circle, draw=teal!75!black, fill=white, inner sep=1.4pt] at (\x,\y) {};
  \node[font=\tiny, teal!65!black, fill=white, inner sep=0.6pt, anchor=east] at (7.80, 58.5) {$\Ghid$/$\Gpub$ Garble (58.3M/s)};

  \draw[purple!70!black, thick, dash dot] (1,7.23) -- (2,14.29) -- (4,27.85) -- (8,47.90);
  \foreach \x/\y in {1/7.23, 2/14.29, 4/27.85, 8/47.90}
    \node[rectangle, draw=purple!70!black, fill=white, inner sep=1.2pt] at (\x,\y) {};
  \node[font=\tiny, purple!70!black, fill=white, inner sep=0.6pt, anchor=east] at (7.80, 41.0) {$7\times$3H / $2{\times}(3,7){+}3$H Garble (47.9M/s)};
\end{tikzpicture}%
}
\caption{Multi-threaded throughput scaling (1--8 threads) on Apple M5 Pro (\texttt{ARMv8-AES NEON}, $\sigma_\tau$). Read-only L1/L2 LUTs scale $6.0\times$ on $8$ cores: $\Gpub$ and $\Ghid$ reach $122.6$M/$120.4$M Eval and $58.3$M Garble/s.}
\Description{Multi-threaded scaling from 1 to 8 threads showing G_pub Eval 122.6M/s, G_hid Eval 120.4M/s, G_hid Garble 58.3M/s outscaling 2x(3,7)+3H and 7x3H.}
\label{fig:mt-scale}
\end{figure}
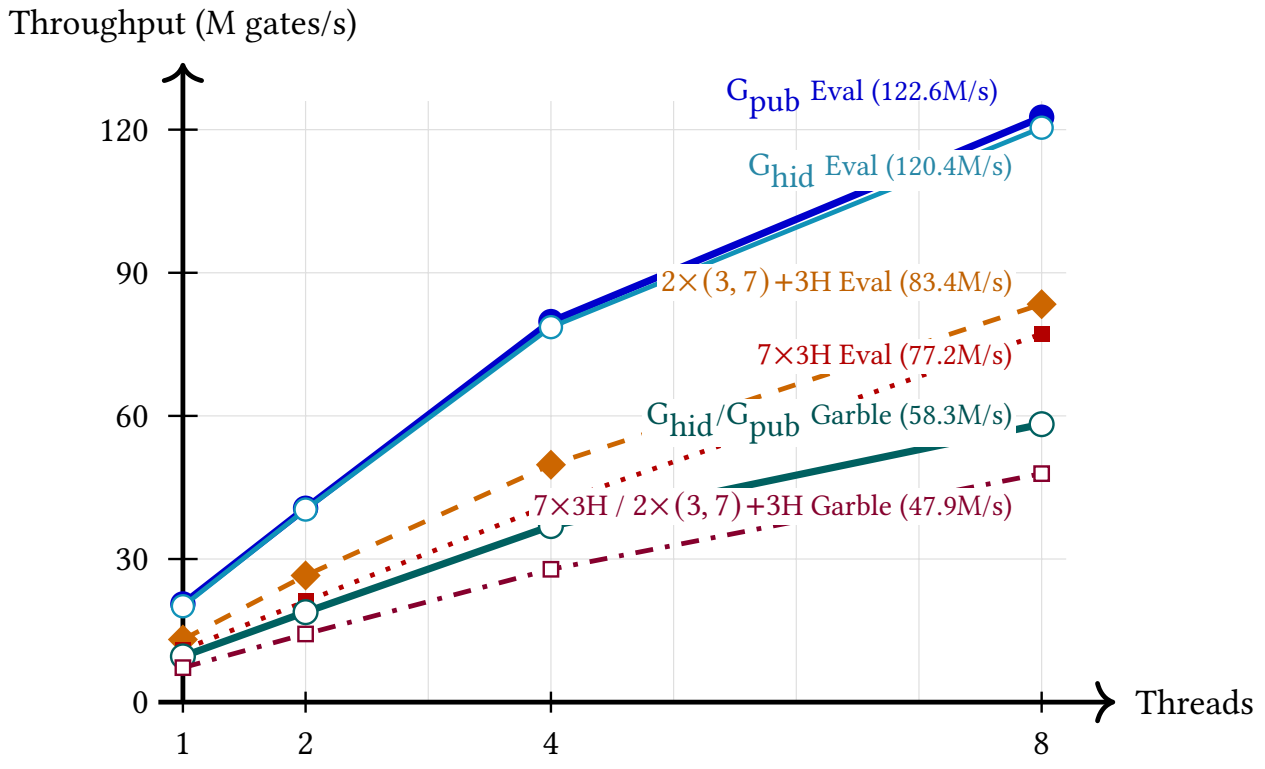

Tables~\ref{tab:bench-hw} and~\ref{tab:bench-mt} and Figures~\ref{fig:bw}--\ref{fig:mt-scale} report hardware-AES measurements on an Apple M5 Pro ($128$\,KB P-core L1d, $16$\,MB L2) using NIST FIPS-197 $\S 5.2$ AES-128 key expansion (KAT-verified) and $\sigma_\tau$~\eqref{eq:sigma-tau} across full C11 implementations of all baselines.

\paragraph{Equal-Footing Baseline Engineering.}
Because every baseline in Tables~\ref{tab:bench-hw}--\ref{tab:e2e} is implemented from scratch in C11, we apply the \emph{exact same} $\ker(N)$-absorbed $4$-bit nibble SIMD-LUT architecture, branchless wire-nibble projection, and $4$-way batched $\TCCR_K^\tau$ calls to $7\times$ Three Halves, hybrid $2\times(3,7)+1\times$ Three Halves, and Liu--Wei's Table~2 $(8,30)$ gate (both $30$-AES and $15$-AES $\Fq$-packed variants). Liu--Wei's $1{,}307.4$\,ns Garble latency ($1{,}247.5$\,ns with $15$-AES packing) is therefore not an artifact of unequal baseline optimization, but an architectural consequence of its $(8,30)$ dimensions: its $360$-bit control vector plus $38\times 40$-bit $V$-matrix ($1{,}880$ bits) expands each nibble entry to $256$\,B ($16$ SIMD XORs/lookup vs.\ $64$\,B / $4$ XORs for $\Ghid$), requires $30\times 8=240$ Garble nibble lookups (vs.\ $82$ for $\Ghid$), and creates a $960$\,KB Garble LUT ($11.1\times$ larger than $\Ghid$'s $86.1$\,KB) plus $1{,}680$\,KB of Eval LUTs ($210$ lookups vs.\ $\Ghid$'s $64$) that spill out of L1d cache.

\paragraph{Throughput, Hidden $4$-LUT Dominance, and Public Boundary.}
$\Gpub$ and $\Ghid$ evaluate in $46.7\text{--}52.3$\,ns ($20.1\text{--}20.6$M evals/s on $1$ thread; $122.6$M/$120.4$M on $8$ threads) and garble in $108.6\text{--}129.3$\,ns ($56.4$M/$58.3$M on $8$ threads), outscaling $7\times$ Three Halves ($77.2$M Eval, $47.9$M Garble) and $2\times(3,7)+1\times$ Three Halves ($83.4$M Eval, $46.7$M Garble). On hidden $4$-LUTs, $\Ghid$ strictly dominates every baseline---beating Liu--Wei $(8,30)$ by $12.0\times$ in $\Garble$ and $3.7\times$ in $\Eval$ ($9.5\times$ combined CPU), while simultaneously improving on $7\times$ Three Halves ($1{,}386$b, $232.1$\,ns, $21$ AES) and hybrid $2\times(3,7)+1\times$ Three Halves ($866$b, $205.9$\,ns, $17$ AES) across wire size, AES calls, and CPU time. On public $4$-$\AND$, $\Gpub$ trades $+80.8$\,ns over $195$-bit Three Halves ($585$b) to save $24$ bits at strict single-layer native $128$-bit width, winning below $297.0$\,Mbps ($371.3$\,Mbps vs.\ $197$-bit; Fig.~\ref{fig:bw}); when a compiler permits two sequential layers and $129$-bit alignment on fully public functions, Theorem~\ref{thm:affine-nf} (\S\ref{sec:lut-comp}) reaches $521\text{--}523$ bits at lower CPU ($125.4$\,ns).

\paragraph{Platform Portability (x86-64 AES-NI).}
All reported timings in Tables~\ref{tab:bench-hw}--\ref{tab:e2e} are measured on ARMv8-AES (native x86-64 server hardware was unavailable during evaluation). Our C11 source includes full x86-64 AES-NI + SSE2 intrinsics (\texttt{-maes -msse4.1}, verified via zero-warning cross-compilation emitting $440$ \texttt{aesenc}/\texttt{aesenclast} instructions, with SSE2 \texttt{pxor} parity for Liu--Wei's $256$\,B accumulators) and ships a runner script (\texttt{run\_x86\_and\_netem.sh} in \texttt{bench/}) for x86-64 servers and Linux \texttt{tc netem}. On server x86-64 cores ($32\text{--}48$\,KB L1d, $256$\,KB--$1$\,MB per-core L2), $\Ghid$'s $7.9$\,KB active Eval working set stays in L1d and its $86.1$\,KB Garble LUT fits in L2, whereas Liu--Wei's $960$\,KB Garble + $1.68$\,MB Eval tables exceed $256\text{--}512$\,KB L2 caches; AES-NI throughput scales with the $15$ vs.\ $17\text{--}30$ AES counts, and all $31.5\%\text{--}58.7\%$ WAN wire savings are platform-independent.

\begin{table}[t]
\centering
\caption{Multi-threaded throughput (M gates/sec) on Apple M5 Pro (\texttt{ARMv8-AES NEON}, $\sigma_\tau$) across all full C11 kernels.}
\label{tab:bench-mt}
\resizebox{\columnwidth}{!}{%
\setlength{\tabcolsep}{4pt}
\begin{tabular}{@{}lrrrr@{}}
\toprule
Kernel (M gates/sec) & 1 thread & 2 threads & 4 threads & 8 threads \\
\midrule
$\Gpub$ Garble (561b) & 5.91$^*$ & 15.30 & 34.24 & \textbf{56.38} \\
$\Gpub$ Eval (561b) & 20.58 & 40.64 & 79.77 & \textbf{122.61} \\
$\Ghid$ Garble (572b) & 9.59 & 18.86 & 36.90 & \textbf{58.26} \\
$\Ghid$ Eval (572b) & 20.10 & 40.37 & 78.60 & \textbf{120.41} \\
\midrule
$7\times$3H Garble (1,386b) & 7.23 & 14.29 & 27.85 & 47.90 \\
$7\times$3H Eval (1,386b) & 11.01 & 21.12 & 41.43 & 77.19 \\
Hybrid $2{\times}(3,7){+}3$H Garble (866b) & 7.24 & 14.17 & 28.09 & 46.70 \\
Hybrid $2{\times}(3,7){+}3$H Eval (866b) & 13.13 & 26.55 & 49.76 & 83.41 \\
\midrule
$3\times$3H Garble (public 585b) & 17.64 & 32.49 & 67.68 & 106.05 \\
$3\times$3H Eval (public 585b) & 22.68 & 42.52 & 84.60 & 144.67 \\
\bottomrule
\multicolumn{5}{@{}l@{}}{\scriptsize $^*$ Cold P-core ramp; steady-state $1$t is $7.7\text{--}9.2$M/s. For $1{,}024$ hidden $4$-LUTs, $\Ghid$ takes $0.156$/$0.026$\,ms vs.\ $7\times$3H $0.233$/$0.035$\,ms ($1$t/$8$t).}
\end{tabular}%
}
\end{table}

\begin{figure}[t]
\centering
\resizebox{\columnwidth}{!}{%
\begin{tikzpicture}[xscale=1.55, yscale=0.82]
  \draw[gray!25, very thin] (0,-0.95) grid[xstep=1, ystep=1] (4,3.5);
  \draw[->, thick] (-0.1,-0.95) -- (4.25,-0.95) node[right, font=\scriptsize] {Bandwidth};
  \draw[->, thick] (0,-0.95) -- (0,3.75) node[above, font=\scriptsize] {Total time ($\mu$s/gate, log)};
  \foreach \x/\lbl in {0/1M, 1/10M, 2/100M, 3/1G, 4/10G}
    \draw (\x,-0.87) -- (\x,-1.03) node[below, font=\scriptsize] {\lbl};
  \foreach \y/\lbl in {0/1, 1/10, 2/100, 3/1000}
    \draw (0.06,\y) -- (-0.06,\y) node[left, font=\scriptsize] {\lbl};

  \fill[green!8] (0,-0.95) rectangle (2.473,3.5);
  \draw[green!50!black, dashed, thin] (2.473,-0.95) -- (2.473,3.5);
  \node[font=\tiny, green!40!black, align=center] at (1.24, -0.52) {$\Gpub$ wins public $4$-$\AND$\\($\le 297.0$\,Mbps vs.\ $195$b)};

  \draw[red!75!black, very thick, dashed] (0,3.142) -- (1,2.143) -- (2,1.149) -- (3,0.209) -- (4,-0.431);
  \draw[purple!75!black, thick, dash dot] (0,2.925) -- (1,1.932) -- (2,0.995) -- (3,0.366) -- (4,0.195);
  \draw[gray!75!black, thick, dotted] (0,2.938) -- (1,1.939) -- (2,0.948) -- (3,0.030) -- (4,-0.534);
  \draw[orange!80!black, thick] (0,2.767) -- (1,1.768) -- (2,0.775) -- (3,-0.164) -- (4,-0.798);
  \draw[blue!80!black, very thick] (0,2.749) -- (1,1.750) -- (2,0.763) -- (3,-0.129) -- (4,-0.624);
  \foreach \x/\y in {0/2.749, 1/1.750, 2/0.763, 3/-0.129, 4/-0.624}
    \node[circle, fill=blue!80!black, inner sep=1.3pt] at (\x,\y) {};

  \node[draw, fill=white, rounded corners=1.5pt, font=\tiny, anchor=north east, align=left] at (3.95, 3.45) {
    \textcolor{red!75!black}{\rule[0.4ex]{0.5em}{1pt}\hspace{0.15em}\rule[0.4ex]{0.5em}{1pt}} $7\times$3H hidden ($1{,}386$b)\\
    \textcolor{purple!75!black}{$-\cdot-\cdot$} Liu--Wei Table~2 ($840$b)\\
    \textcolor{gray!75!black}{$\cdots\cdots$} $2{\times}(3,7){+}3$H hidden ($866$b)\\
    \textcolor{orange!80!black}{\rule[0.4ex]{1.2em}{0.9pt}} $3\times$3H (\S6.1, $585$b)\\
    \textcolor{blue!80!black}{\rule[0.4ex]{1.2em}{1.2pt}} Ours $\Gpub$/$\Ghid$ ($561$/$572$b)
  };
\end{tikzpicture}%
}
\caption{Combined compute and serialization time ($\mu$s/gate, log--log) vs.\ bandwidth across all full C11 implementations. $\Ghid$ outperforms $7\times$3H, $2{\times}(3,7){+}3$H, and Liu--Wei Table~2 $(8,30)$ at every bandwidth; on public $4$-$\AND$, $\Gpub$ beats $195$-bit $3\times$3H below $297.0$\,Mbps ($371.3$\,Mbps vs.\ $197$-bit).}
\Description{Log-log latency vs bandwidth comparing 7x3H, Liu-Wei Table 2 (840b), hybrid 2x(3,7)+3H, 3x3H (585b), and our G_pub/G_hid with public 4-AND crossover at 297.0 Mbps.}
\label{fig:bw}
\end{figure}
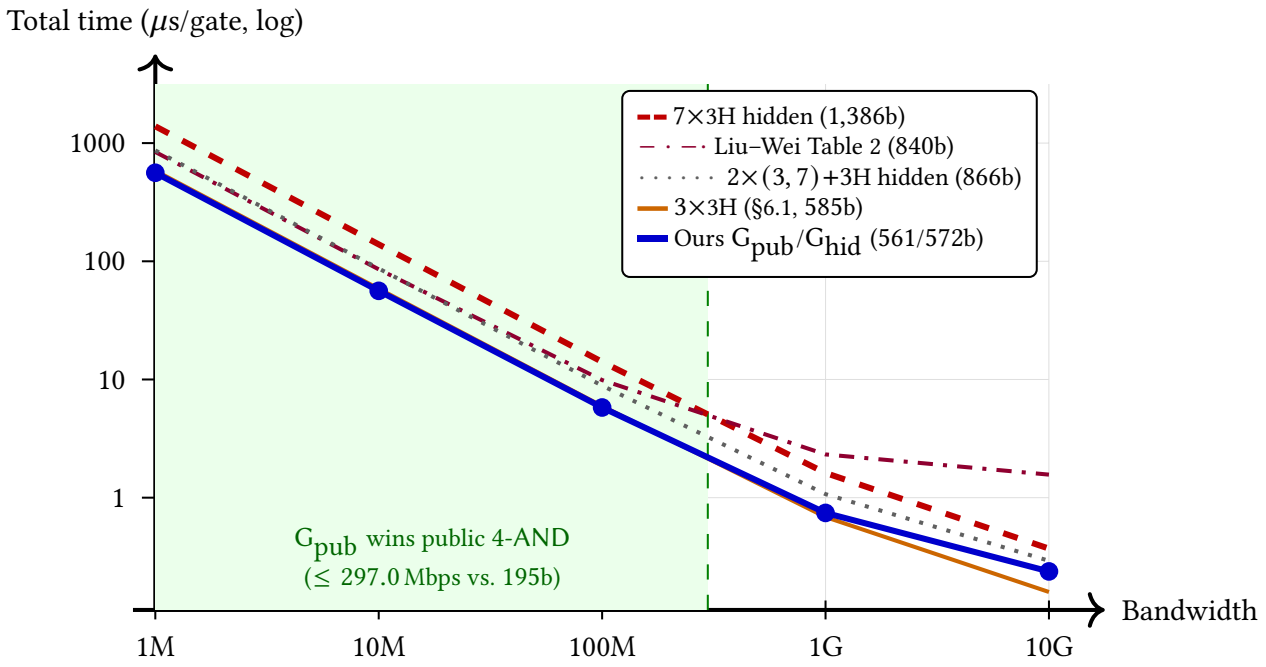

\subsection{Round-Pipelined 2PC Evaluation With WAN Propagation Delay}

To evaluate end-to-end execution including bitstream packing, streaming overlap, and real WAN propagation delay (RTT), we run concurrent Garbler and Evaluator threads over POSIX \texttt{SOCK\_STREAM} sockets connected through a real-time two-thread bandwidth-delay-product (BDP) WAN relay: an ingress serializer paces $4$\,KB frames at the bottleneck rate $\mathrm{BW}$, and an egress delivery thread holds each in-flight frame for one-way propagation time $\mathrm{RTT}/2$ before forwarding it to the Evaluator. Every hidden-$4$-LUT backend evaluates the same $10$-round FIPS-197 \texttt{AES-128} circuit~\cite{nist2001aes}---$160$ S-boxes of $22$ $4$-LUTs each via the $\mathrm{GF}(((2^2)^2)^2)$ tower field ($3{,}520$ hidden $4$-LUTs; AddRoundKey, ShiftRows, MixColumns via Free-$\XOR$)---with \emph{round-by-round streaming pipelining}: each AES round ($352$ $4$-LUTs, an exact byte boundary for all five backends) is flushed immediately as soon as garbled and evaluated immediately upon arrival, verifying all $128$ streamed output labels against NIST Appendix~C.1 (\texttt{69c4e0d8 6a7b0430 d8cdb780 70b4c55a}).

Table~\ref{tab:e2e} ($3$-run warmed median) reports five regimes: unpaced loopback ($0$\,ms RTT), $1$\,Gbps / $1$\,ms RTT, $100$\,Mbps / $40$\,ms RTT ($20$\,ms one-way), $10$\,Mbps / $80$\,ms RTT ($40$\,ms one-way), and $16$-block streamed \texttt{AES-128} ($56{,}320$ hidden $4$-LUTs) at $100$\,Mbps / $40$\,ms RTT. Three findings stand out:
(1)~\emph{Depth-independent single $\mathrm{RTT}/2$ flight:} because online streaming is unidirectional, round-pipelining hides compute behind transfer and incurs only one $\mathrm{RTT}/2$ across all $10$ AES rounds (returning the $16$-byte output adds the return $\mathrm{RTT}/2$); comparing $0$-RTT vs.\ $40$\,ms-RTT for $\Ghid$ gives $20.32\to 40.31$\,ms ($+19.99$\,ms $\approx\mathrm{RTT}/2$, vs.\ $40.13$\,ms BDP floor).
(2)~\emph{Consistent LAN/WAN speedup:} on one \texttt{AES-128} block, $\Ghid$ ($251.7$\,KB) is fastest everywhere: $1.38\times$ to $9.69\times$ unpaced, $1.41\times$ to $2.51\times$ at $1$\,Gbps / $1$\,ms (where Liu--Wei stays CPU-bound), $1.25\times$ to $1.71\times$ at $100$\,Mbps / $40$\,ms, and $1.40\times$ to $2.19\times$ at $10$\,Mbps / $80$\,ms.
(3)~\emph{Multi-block RTT amortization:} over $16$ streamed blocks ($4.03$\,MB vs.\ $5.91\text{--}9.76$\,MB) at $100$\,Mbps / $40$\,ms, the $20$\,ms flight falls to $5.8\%$ of runtime, restoring wire-ratio speedups ($1.44\times$ over Liu--Wei, $1.48\times$ over hybrid $2\times(3,7)+3$H, and $2.34\times$ over $7\times$3H).
On public \texttt{EQ-64} and \texttt{EQ-256} ($1{,}473$ and $5{,}961$\,B vs.\ $1{,}536$ and $6{,}216$\,B), $0$-RTT bandwidth-paced sockets confirm the $297.0$\,Mbps crossover against $195$-bit Three Halves ($0.493$ vs.\ $0.508$\,ms at $100$\,Mbps; $4.90$ vs.\ $5.15$\,ms at $10$\,Mbps on \texttt{EQ-256}), whereas under $40$\,ms WAN RTT, $\mathrm{RTT}/2=20$\,ms dwarfs $6$\,KB payloads---confirming why larger hidden-$4$-LUT workloads are $\Ghid$'s main systems win.

\begin{table*}[t]
\centering
\caption{Round-pipelined concurrent 2PC benchmark on full $10$-round hidden FIPS-197 \texttt{AES-128} ($3{,}520$ hidden $4$-LUTs, exact NIST Appendix~C.1~\cite{nist2001aes} verification on streamed output; $3$-run warmed median) over POSIX \texttt{SOCK\_STREAM} sockets with a real-time BDP WAN propagation-delay relay ($\mathrm{RTT}/2$ one-way unidirectional streaming).}
\label{tab:e2e}
\resizebox{\textwidth}{!}{%
\setlength{\tabcolsep}{4.0pt}
\begin{tabular}{@{}lrrrrrrr@{}}
\toprule
Hidden \texttt{AES-128} Backend (Full C11, Pipelined) & Wire/Blk & Sock ($0$\,ms) & $1$\,Gbps / $1$\,ms & $100$\,Mbps / $40$\,ms & $10$\,Mbps / $80$\,ms & $16\times$ @ $100$M / $40$ms & $\Ghid$ Speedup (1G / 100M / $16\times$) \\
\midrule
$7\times$ Three Halves ($1{,}386$b, $21$E)~\cite{rosulek2021three} & 609.8\,KB & 1.173\,ms & 5.597\,ms & 68.998\,ms & 528.62\,ms & 800.96\,ms & \textbf{2.10$\times$} / \textbf{1.71$\times$} / \textbf{2.34$\times$} \\
Hybrid $2{\times}(3,7){+}3$H ($866$b, $17$E)~\cite{liu2026linear,rosulek2021three} & 381.0\,KB & 0.899\,ms & 3.757\,ms & 50.699\,ms & 345.14\,ms & 507.97\,ms & \textbf{1.41$\times$} / \textbf{1.26$\times$} / \textbf{1.48$\times$} \\
Liu--Wei Table~2 $(8,30)$ [$30$E]~\cite{liu2026linear} & 369.6\,KB & 6.298\,ms & 6.673\,ms & 50.397\,ms & 337.93\,ms & 494.38\,ms & \textbf{2.51$\times$} / \textbf{1.25$\times$} / \textbf{1.44$\times$} \\
Liu--Wei Table~2 $\Fq$ [$15$E]~\cite{liu2026linear} & 369.6\,KB & 6.162\,ms & 6.450\,ms & 50.404\,ms & 337.55\,ms & 494.04\,ms & \textbf{2.42$\times$} / \textbf{1.25$\times$} / \textbf{1.44$\times$} \\
\textbf{Ours $\Ghid$ ($572$b, $15$E)} & \textbf{251.7\,KB} & \textbf{0.650\,ms} & \textbf{2.663\,ms} & \textbf{40.312\,ms} & \textbf{241.59\,ms} & \textbf{342.36\,ms} & \textbf{1.00$\times$ (fastest in all)} \\
\bottomrule
\end{tabular}%
}
\end{table*}

\subsection{Affine Normal Form of Odd-Weight 4-LUTs and Compiler Trade-Offs}
\label{sec:lut-comp}

\paragraph{Balanced $\AND$ Trees and Multiplicative Complexity.}
Table~\ref{tab:and-tree} compares balanced $N$-input $\AND$ trees at native $128$-bit width. For $N=64$, $21$ instances of $\Gpub$ require $11{,}781$ bits ($187.00$ bits/$\AND$, $315$ AES calls) and execute in $2.23\,\mu$s $\Garble$ and $0.90\,\mu$s $\Eval$ on one thread; at uniform $132$-bit width, mixed $3$- and $4$-input slicing reaches $10{,}524$ bits. Exhaustive enumeration over all $65{,}536$ $4$-input Boolean functions (matching~\cite{boyar2010new}) gives $\mathrm{MC}=0$: $32$ ($0.05\%$); $\mathrm{MC}=1$: $1{,}120$ ($1.71\%$); $\mathrm{MC}=2$: $31{,}616$ ($48.24\%$, all even weight); and $\mathrm{MC}=3$: $32{,}768$ ($50.0\%$: $\mathrm{MC}(f)=3 \iff \deg(f)=4 \iff \wt(f)$ odd).

\begin{theorem}[Affine Normal Form and Order-Dependent $3+2$ Decomposition]
\label{thm:affine-nf}
Every odd-weight $4$-input Boolean function $f:\Ft^4\to\Ft$ is affinely equivalent via an invertible transformation $y = Mx + a$ ($M\in\mathrm{GL}_4(\Ft), a\in\Ft^4$) to
\begin{equation}
\label{eq:affine-nf}
f(x) \;=\; y_1 y_2 y_3 y_4 + b\,y_1 y_2 + c\,y_3 y_4 + L(y),
\end{equation}
where $L$ is affine and $(b,c)\in\{(0,0),(1,0),(1,1)\}$ corresponds to Dickson symplectic rank $0, 2, 4$. Consequently, for public odd-weight $4$-LUTs:
\begin{enumerate}
    \item \emph{Order $2$-$\AND \to 3$-LUT ($100\%$ coverage):} Setting $t = y_1 y_2$ yields $f(x) = h(t,y_3,y_4) + L'(y)$ with $h(t,y_3,y_4)=t y_3 y_4 + b t + c y_3 y_4$, realizing all $32{,}768$ odd-weight $4$-LUTs in two sequential gates ($197 + 326 = 523$ bits under $128{\leftrightarrow}129$-bit alignment, $521$ bits with $195$-bit Three Halves, or $536$ bits at uniform $132$-bit width).
    \item \emph{Reverse order $3$-LUT $\to 2$-$\AND$ ($56.25\%$ coverage):} Factoring $f(x)=\ell(x)\cdot g(x)+L'(x)$ covers only Dickson rank $\le 2$ ($512 + 17{,}920 = 18{,}432$ functions), omitting all $14{,}336$ ($43.75\%$) rank-$4$ functions.
\end{enumerate}
\end{theorem}
\begin{proof}
Since $\wt(f)$ is odd, $\deg(f)=4$. Translating $u = x\oplus a_0$ eliminates all four degree-$3$ terms, giving $f(u\oplus a_0) = u_1u_2u_3u_4 + Q(u) + L_0(u)$ for a homogeneous quadratic form $Q$. By Dickson's theorem on alternating bilinear forms over $\Ft^4$, there exists $M\in\mathrm{GL}_4(\Ft)$ such that $Q(M^{-1}z) = b\,z_1z_2 + c\,z_3z_4 + L_1(z)$ with $(b,c)\in\{(0,0),(1,0),(1,1)\}$. Because $u_1u_2u_3u_4 = \mathbf{1}_{u=\mathbf{1}}$ is a single-point indicator, substituting $u = M^{-1}z$ gives $\mathbf{1}_{z=M\mathbf{1}}$; shifting $y = z \oplus M\mathbf{1}\oplus\mathbf{1}$ restores $\mathbf{1}_{y=\mathbf{1}} = y_1y_2y_3y_4$ without introducing degree-$2$ or degree-$3$ terms, while changing $b\,z_1z_2+c\,z_3z_4$ only by affine terms. This establishes~\eqref{eq:affine-nf}. Appendix~\ref{app:reverse-order} proves part~(2) and the exact counts.
\end{proof}

\begin{table}[t]
\centering
\caption{Balanced $N$-input $\AND$ tree ($N-1$ $\AND$s) at native $128$-bit Free-$\XOR$ labels, with adaptive one-hot~\cite{heath2021onehot,heath2025tensor} for reference.}
\label{tab:and-tree}
\resizebox{\columnwidth}{!}{%
\setlength{\tabcolsep}{3.5pt}
\begin{tabular}{@{}llrrr@{}}
\toprule
$N$ & Scheme & Total (b) & b/$\AND$ & Eval AES \\
\midrule
\multirow{5}{*}{64}
  & $2$-$\AND$ Three Halves (197b)~\cite{rosulek2021three} & 12,411 & 197.00 & 189 \\
  & $2$-$\AND$ 3H + syndrome tail ($t{=}3$, 192b)~\cite{rosulek2021three} & 12,096 & 192.00 & 630 \\
  & Variable-width $2$-$\AND$ (short int.)~\cite{rosulek2021three} & 12,004 & 190.54 & 607 \\
  & \textbf{Ours: $21\times \Gpub$ (full 128b)} & \textbf{11,781} & \textbf{187.00} & \textbf{315} \\
  & Adaptive one-hot ($k{=}5,6$)~\cite{heath2021onehot,heath2025tensor} & 10,394 & 164.98 & 1,497 \\
\midrule
128 & \textbf{Ours: $42\times \Gpub$ + $1\times$ 192b} & \textbf{23,754} & \textbf{187.04} & \textbf{640} \\
256 & \textbf{Ours: $85\times \Gpub$ (full 128b)} & \textbf{47,685} & \textbf{187.00} & \textbf{1,275} \\
\bottomrule
\end{tabular}%
}
\end{table}

\begin{table}[t]
\centering
\caption{4-LUT garbling cost (bits, $\lambda=128$) across all $65{,}536$ $4$-input functions: single-layer native $128$-bit ($\Gpub$/$\Ghid$) vs.\ two-layer $2$-$\AND{\to}3$-LUT (Theorem~\ref{thm:affine-nf}) and hidden baselines.}
\label{tab:4lut}
\resizebox{\columnwidth}{!}{%
\setlength{\tabcolsep}{3.0pt}
\begin{tabular}{@{}lrrrr@{}}
\toprule
4-LUT Workload & 3H & $3{+}2$ (2-layer) & LW~\cite{liu2026linear} & \textbf{Ours (1-layer)} \\
\midrule
Public odd 4-LUT (all $32{,}768$) & 591 & \textbf{523}$^\dagger$ ($2{\to}3$) & 835 & 561 ($\Gpub$) \\
Uniform public 4-LUT (avg., $197$b even) & 488.94 & \textbf{454.94}$^\dagger$ & 835.00 & 473.94 \\
Hidden 4-LUT (all $2^{16}$) & 1,386$^\ddagger$ & 866$^{\dagger\ddagger}$ & 835 & \textbf{572 ($\Ghid$)} \\
\bottomrule
\multicolumn{5}{@{}l@{}}{\scriptsize $^\dagger$ $128{\leftrightarrow}129$-bit alignment ($536$b at $132$b; $524$b$\Rightarrow 455.44$b avg; $192$b even$\Rightarrow 469.03$b for $\Gpub$). $^\ddagger$ Packed ($1{,}383$/$865$b with 5b MUX).}
\end{tabular}%
}
\end{table}

\paragraph{Decision Boundary for 2PC Compilers.}
Theorem~\ref{thm:affine-nf} gives EMP-toolkit~\cite{wang2016emp}, TinyGarble~\cite{songhori2015tinygarble}, and ABC $4$-LUT (\texttt{if -K 4})~\cite{brayton2010abc} a clean three-way rule (Table~\ref{tab:4lut}):
(1)~\emph{Hidden $4$-LUTs ($2^{16}$ functions):} the affine change $(M,a,b,c)$ and wiring in~\eqref{eq:affine-nf} leak $f$, so $\Ghid$ ($572$b) strictly dominates $7\times$3H ($1{,}386$b), $2\times(3,7)+3$H ($866$b), and Liu--Wei ($835$b).
(2)~\emph{Public-parity hidden $4$-LUTs ($2^{15}$ functions) or strict single-layer $128$-bit public WAN gates ($\le 297$\,Mbps):} $\Gpub$ ($561$b) hides same-parity tables and avoids cross-layer depth and $128{\leftrightarrow}129$-bit shims.
(3)~\emph{Fully public $4$-LUTs allowing two layers and $129$/$132$-bit alignment:} $2$-$\AND\to 3$-LUT ($521\text{--}523$b, $454.94$b avg., $125.4$\,ns) beats $\Gpub$, whereas $3$-LUT$\to 2$-$\AND$ misses $43.75\%$ of odd functions.

\section{Related Work}
\label{sec:related}

\paragraph{Two-Input Garbling and Lower Bounds.}
Yao's scheme~\cite{yao1986generate} with point-and-permute~\cite{beaver1990round}, row reduction~\cite{naor1999privacy,pinkas2009secure}, Free-$\XOR$~\cite{kolesnikov2008improved}, and FleXOR~\cite{kolesnikov2014flexor} led to Half Gates ($2\lambda$b/$\AND$)~\cite{zahur2015two}. Rosulek and Roy~\cite{rosulek2021three} reached $1.5\lambda+5$b via $2$-slice linear slicing, matched by Januzelli et al.'s $1.5\lambda-o(\lambda)$ bound~\cite{januzelli2025lower}; Theorem~\ref{thm:2plane} extends subspace bounds to multi-output slicing, establishing $s=2$ optimality on cycles including Keccak $\chi$~\cite{bertoni2013keccak}.

\paragraph{Multi-Input, One-Hot, and Hidden-Function Garbling.}
Stacked garbling~\cite{heath2020stacked,haque2022garbled} compresses disjunctive branches orthogonally. One-hot garbling~\cite{heath2021onehot} and its logarithmic-row LUT~\cite{heath2024logrow} and tensor-gate~\cite{heath2025tensor} extensions reach $O(k\lambda)$ communication via adaptive trees; Theorem~\ref{thm:kand-lb} locates their $k=4\to 5$ crossover against linear slicing. Universal circuits~\cite{valiant1976universal,kiss2016valiant} hide topology at $O(|C|\log|C|)$ cost, whereas $\Ghid$ hides arbitrary $4$-LUTs on a fixed ABC/TinyGarble netlist~\cite{brayton2010abc,songhori2015tinygarble} in $572$b. Liu and Wei~\cite{liu2026linear} built binary $(3,7)$ gates for $k=3$ but relied on $\Fq$ expansion for $k=4$ ($835$b, $30$ hashes); we resolve native binary $k=4$, orthogonal to lattice~\cite{bitgc2024} and asymptotic batched ROM garbling~\cite{li2026packed}.

\paragraph{Fixed-Key AES and Malicious 2PC\@.}
JustGarble~\cite{bellare2013efficient} and Guo et al.~\cite{guo2020efficient,guo2020better} formalized fixed-key AES $\TCCR$ garbling. Our $\sigma_\tau$ extends ideal-permutation security to $4$-slice circular masks without entropy loss, and $7+7+1$ decoupling keeps $\dim(L_a)\le 12$ for one AES call/slot. Native $128$-bit Free-$\XOR$ outputs compose directly with EMP-toolkit~\cite{wang2016emp} and Dual Execution~\cite{huang2012quid}, complementing Authenticated Garbling~\cite{wang2017authenticated}.

\section{Conclusion and Open Problems}
\label{sec:conclusion}

Via $7+7+1$ block decoupling, we constructed the first native binary $(4,15)$ linear-slicing gates over $\Ft$, reducing $4$-input gates at $\lambda=128$ from $835$b ($30$ hashes)~\cite{liu2026linear} to $572$b for universal hidden $4$-LUTs ($\Ghid$) and $561$b for public-parity gates ($\Gpub$), using $15$ single-call fixed-key AES evaluations. With $\sigma_\tau$, we gave self-contained proofs of circuit-level $\mathsf{prv.sim}$ and $\mathsf{oblv.sim}$ under shared $\Delta$ in both the programmable ROM and ideal-permutation models. On ARMv8-AES (with verified x86-64 AES-NI compilation), $\ker(N)$-absorbed L1-resident LUTs achieve $46.7\text{--}52.3$\,ns evaluation and beat all identically engineered hidden baselines on round-pipelined $10$-round hidden AES-128 across LAN and WAN-RTT POSIX sockets. Together with the $k=4\to 5$ crossover, the $2$-plane submodularity bound, and the $2$-$\AND\to 3$-LUT compiler boundary, these results map both the practical capabilities and structural limits of acyclic linear slicing.

Three open problems remain: (1) closing the $s\ge 3$ gap on Keccak $\chi$ ($7.083\lambda$ vs.\ $7.5\lambda$, smallest open $(3,22)$); (2) tight lower bounds on $\dim D_{\mathrm{closed}}$ for native $(4,15)$ matrices; and (3) extending linear slicing to per-wire IT-MACs for Authenticated Garbling~\cite{wang2017authenticated}.

\bibliographystyle{ACM-Reference-Format}
\bibliography{refs}

\clearpage
\onecolumn
\appendix

\section{Explicit Gate Specifications}
\label{app:matrices}

Table~\ref{tab:slots} lists all $15$ slots of $\Gpub$ and $\Ghid$ with their algebraic degree, slice support, and per-pad control mask dimensions $\dim(L_{2j,2j+1}) \le 12$ (confirming $32+\dim L_a \le 44 \le 128$ bits, i.e., one fixed-key AES call per slot).

\begin{table}[htbp]
\centering
\caption{Slot-by-slot specification of $\Gpub$ (public parity: $D=81$, $561$b) and $\Ghid$ (fully hidden: $D=92$, $572$b). Every pad class uses $\le 12$ control bits ($+32$ main bits $\le 44 \le 128$ bits, requiring one fixed-key AES-128 call per slot).}
\label{tab:slots}
\small
\setlength{\tabcolsep}{5pt}
\begin{tabular}{@{}r|cccr|cccr@{}}
\toprule
 & \multicolumn{4}{c|}{$\Gpub$ (Public parity: 561b)} & \multicolumn{4}{c}{$\Ghid$ (Fully hidden: 572b)} \\
$j$ & $(\ell_j, c_j, d_j)$ & Deg & Supp & $\dim(L_{2j,2j+1})$ & $(\ell_j, c_j, d_j)$ & Deg & Supp & $\dim(L_{2j,2j+1})$ \\
\midrule
 0 & $(12,2,0)$     & 1 & \texttt{0010} & $(12,12)$ & $(1,1,0)$      & 1 & \texttt{0001} & $(12,12)$ \\
 1 & $(13,1,0)$     & 1 & \texttt{0001} & $(12,12)$ & $(13,3,1)$     & 2 & \texttt{0011} & $(11,11)$ \\
 2 & $(15,1,1)$     & 2 & \texttt{0011} & $(11,11)$ & $(7,2,1)$      & 2 & \texttt{0011} & $(9,9)$   \\
 3 & $(4,3,2)$      & 2 & \texttt{0011} & $(11,11)$ & $(9,2,0)$      & 1 & \texttt{0010} & $(12,12)$ \\
 4 & $(11,2,2)$     & 2 & \texttt{0011} & $(9,9)$   & $(11,1,8)$     & 2 & \texttt{0011} & $(11,11)$ \\
 5 & $(10,3,5)$     & 3 & \texttt{0011} & $(10,10)$ & $(2,2,3)$      & 3 & \texttt{0011} & $(8,8)$   \\
 6 & $(5,2,4)$      & 3 & \texttt{0011} & $(10,10)$ & $(15,2,16)$    & 3 & \texttt{0011} & $(8,8)$   \\
\midrule
 7 & $(4,4,0)$      & 1 & \texttt{0100} & $(10,10)$ & $(2,4,0)$      & 1 & \texttt{0100} & $(12,12)$ \\
 8 & $(5,8,0)$      & 1 & \texttt{1000} & $(10,10)$ & $(5,8,0)$      & 1 & \texttt{1000} & $(12,12)$ \\
 9 & $(9,12,256)$   & 2 & \texttt{1100} & $(10,10)$ & $(4,12,256)$   & 2 & \texttt{1100} & $(11,11)$ \\
10 & $(13,12,128)$  & 2 & \texttt{1100} & $(8,8)$   & $(8,12,128)$   & 2 & \texttt{1100} & $(9,9)$   \\
11 & $(3,8,128)$    & 2 & \texttt{1100} & $(10,10)$ & $(14,8,128)$   & 2 & \texttt{1100} & $(11,11)$ \\
12 & $(15,8,512)$   & 3 & \texttt{1100} & $(7,7)$   & $(15,8,512)$   & 3 & \texttt{1100} & $(8,8)$   \\
13 & $(12,12,2176)$ & 3 & \texttt{1100} & $(6,6)$   & $(1,12,2176)$  & 3 & \texttt{1100} & $(8,8)$   \\
\midrule
14 & $(15,13,264)$  & 3 & \texttt{1111} & $(5,5)$   & $(15,13,264)$  & 2 & \texttt{1111} & $(10,10)$ \\
\bottomrule
\end{tabular}
\end{table}

\section{Explicit Dual Certificate for Keccak \texorpdfstring{$\chi$ ($r/s \ge 85/12$)}{Chi (r/s >= 85/12)}}
\label{app:certs}

Table~\ref{tab:chi-cert} gives the $D_5$-symmetric rational dual certificate proving $r/s\ge 85/12$ for Keccak $\chi$ ($C_5$) under Theorem~\ref{thm:2plane}. Every $q\in\Ft^5\setminus\{0\}$ satisfies $\sum_{P\ni q} w_P + z_q = 1$, giving total $3{,}400/(30\cdot 16) = 85/12 \approx 7.0833$.

\begin{table}[htbp]
\centering
\caption{Exact $D_5$-symmetric rational dual certificate proving $r/s \ge 85/12$ for Keccak $\chi$ ($C_5$) in Theorem~\ref{thm:2plane}.}
\label{tab:chi-cert}
\small
\setlength{\tabcolsep}{5pt}
\begin{tabular}{@{}lcrrrrrr@{}}
\toprule
Orbit Representative (5-bit masks) & Size & Weight & $\rho_q$s & $\dim\bigcap D$ & $\sum\dim(D{+}D)$ & $\beta(P)$ & Contrib.\ ($\times 30$) \\
\midrule
$(\texttt{00001}, \texttt{01100}, \texttt{01101})$ & 5 & $22/30$ & $(2,3,3)$ & 0 & 15 & 10 & 1,100 \\
$(\texttt{00001}, \texttt{01110}, \texttt{01111})$ & 10 & $1/30$ & $(2,4,4)$ & 1 & 15 & 11 & 110 \\
$(\texttt{00001}, \texttt{11110}, \texttt{11111})$ & 5 & $6/30$ & $(2,4,4)$ & 1 & 15 & 11 & 330 \\
$(\texttt{00011}, \texttt{01001}, \texttt{01010})$ & 5 & $8/30$ & $(3,3,3)$ & 1 & 15 & 11 & 440 \\
$(\texttt{00101}, \texttt{11001}, \texttt{11100})$ & 5 & $14/30$ & $(3,4,4)$ & 2 & 15 & 12 & 840 \\
$(\texttt{01011}, \texttt{10101}, \texttt{11110})$ & 5 & $4/30$ & $(3,3,4)$ & 1 & 15 & 11 & 220 \\
Pointwise \texttt{01111} (wt $4$) & 5 & $18/30$ & $4$ & --- & --- & $4$ & 360 \\
\midrule
\multicolumn{7}{r}{\textbf{Total $= 3{,}400 / (30 \cdot 16) = \mathbf{85/12 \approx 7.0833}$}} & \textbf{3,400} \\
\bottomrule
\end{tabular}
\end{table}

\section{Reverse Order in Theorem~\ref{thm:affine-nf}}
\label{app:reverse-order}
We prove part~(2) of Theorem~\ref{thm:affine-nf}. Write $h$ for the first
LUT output. The last AND must contribute to the output, and at least
one of its inputs must contain $h$, since the target degree is four.
If both contain it, the identity
$(h+a)(h+b)=(h+a)(1+a+b)$ reduces to one occurrence among the inputs.
The output therefore has the form $(h+a)d+e h+L'$ for affine
$a,d,L'$ and $e\in\{0,1\}$. Absorbing $e$ into $d$ and $ea$ into the
affine tail shows that the function is affine on the hyperplane
$d+e=0$. Here $d$ is nonconstant by the degree requirement.

In the coordinates of~\eqref{eq:affine-nf}, the quartic term is the
indicator of the all-ones point. On a hyperplane through this point
its restriction has degree three, so the restriction cannot be affine.
On a hyperplane missing the point, an affine restriction would require
the quadratic polar form to vanish on the three-dimensional direction
space $U$. At rank four this would give $U\subseteq U^\perp$ with
$\dim U^\perp=1$, which is impossible. At ranks zero and two we have
$c=0$, and the factorization
$f=y_1(y_2y_3y_4+b y_2)+L(y)$ realizes the LUT-first order.

For the count, the four cubic coefficients determine a unique point
$p$ for which $f+\mathbf{1}_{x=p}$ has degree at most two. Indeed,
the cubic coefficient missing $x_i$ of the point indicator is $1+p_i$.
There are $2^6$ alternating forms, one of rank zero and
$(15\cdot14)/(3\cdot2)=35$ of rank two, since each two-dimensional
radical gives a unique nonzero alternating form on the quotient.
Each form allows $16$ points and $32$ affine tails. Thus the LUT-first
order covers $36\cdot16\cdot32=18{,}432$ functions and excludes
$28\cdot16\cdot32=14{,}336$.

\section{Artifact Availability and Ethics}
\label{app:open-science}

All verification scripts, lookup-table generators, and C11 implementations used to check the algebraic invariants, rational dual certificates, and benchmark tables in this paper are publicly available at \url{https://github.com/Esion-lin/garbledcircuit}~\cite{lu2026garbledcircuit}:
\begin{itemize}
    \item \emph{Algebraic verifier:} checks all invariants of $\Gpub$ and $\Ghid$ (Table~\ref{tab:cert}), $1{,}280$ evaluations per mode, the $64$-$\AND$ tree, the rational dual certificates for Theorem~\ref{thm:2plane} (including $C_6$ at $821/96$ and Table~\ref{tab:chi-cert}), and all $524{,}288$ evaluations of Theorem~\ref{thm:affine-nf}.
    \item \emph{Table generators and C11 benchmarks:} generate precomputed $\ker(N)$-absorbed lookup tables for $\Gpub$, $\Ghid$, and all baseline gates; run \texttt{bench/run\_x86\_and\_netem.sh} (compiling with \texttt{-O3 -Wall -Wextra} on ARMv8 \texttt{-march=armv8-a+aes} or x86-64 \texttt{-maes -msse4.1}) to reproduce Tables~\ref{tab:mem}--\ref{tab:e2e} and Figures~\ref{fig:bw}--\ref{fig:mt-scale}.
\end{itemize}
This work involves no human subjects, private user datasets, or vulnerability disclosures.
\end{document}